\documentclass[a4paper,11pt]{article}
\pdfoutput=1
\usepackage{jheppub}
\usepackage[utf8]{inputenc}
\PassOptionsToPackage{usenames,dvipsnames}{xcolor}
\usepackage{subcaption}\usepackage{bm}\usepackage{slashed}
\usepackage{tikz}
\usetikzlibrary{trees}
\usetikzlibrary{decorations.pathmorphing}
\usetikzlibrary{decorations.markings}
\usetikzlibrary{shapes.misc}
\usepackage{comment}

\usepackage{xcolor}
\usepackage[normalem]{ulem}

\providecommand{\aS}{\alpha_{s}}\providecommand{\LQCD}{\Lambda_{\mathrm{QCD}}}

\title{Prompt atmospheric neutrinos and the dilute-dense CGC: a reappraisal}

\author[a]{Maria Vittoria Garzelli,}
\author[b,c]{Allencris John Rubesh Rajan,}
\author[d,e,f]{Pieter Taels}

\affiliation[a]{II.\ Institut f\"ur Theoretische Physik, Universit\"at Hamburg,\\ Luruper Chaussee 149, D-22761 Hamburg, Germany}
\affiliation[b]{Universit\'e Paris-Saclay, CNRS, IJCLab,\\ 91405 Orsay, France}
\affiliation[c]{School of Physics, University College Dublin,\\ Dublin 4, Ireland}
\affiliation[d]{Dipartimento di Fisica, Universit\`a di Cagliari,\\ Cittadella Universitaria, I-09042 Monserrato (CA), Italy}
\affiliation[e]{INFN, Sezione di Cagliari,\\ Cittadella Universitaria, I-09042 Monserrato (CA), Italy}
\affiliation[f]{Departement fysica, Universiteit Antwerpen,\\ Groenenborgerlaan 170, 2020 Antwerp, Belgium}

\emailAdd{maria.vittoria.garzelli@desy.de}
\emailAdd{allen.johnrubeshrajan@ucdconnect.ie}
\emailAdd{pieter.taels@uantwerpen.be}

\abstract{
We present a computation of charm production in $pp$ and $pA$ collisions and the resulting prompt atmospheric neutrino fluxes in the hybrid Colour Glass Condensate (CGC) approach. We work at leading order and rescale our predictions by $K$-factors fitted to LHCb experimental data. We compare our results to earlier calculations in standard collinear factorisation and in the dipole picture. We also carefully study the various approximations under which our CGC calculation reduces to these dipole approaches and the impact of these approximations on the predictions. In addition, we accompany our predictions with an estimate of uncertainties arising from different inputs, and discuss the kinematic limits of our approach, which is best suited to high energies. Our predictions for the prompt neutrino fluxes agree well with those obtained in collinear factorisation, and lie well below the IceCube upper limits.}


\begin{document}
\maketitle
\flushbottom

\section{Introduction}
Prompt neutrinos are a background for the search for highly energetic neutrinos emitted from distant astrophysical sources, explored at very large volume neutrino telescopes. They are emitted by the decays of heavy-flavoured hadrons produced by the interactions of high-energy cosmic rays with the nuclei in the Earth's atmosphere. They are thus a part of the so-called atmospheric neutrino flux, of relevance at high energy, where the conventional component, related to the production and decay of light hadrons (mainly charged pions and kaons), is suppressed due to the limited thickness of the Earth's atmosphere compared to their decay lengths. Although the existence of atmospheric prompt neutrinos has been predicted by many theoretical calculations~\cite{Enberg:2008te,Gauld:2015kvh,Bhattacharya:2016jce,Zenaiev:2019ktw,Ostapchenko:2025jlz}, so far they have not been observed by the experimental collaborations. IceCube has, however, constrained the diffuse atmospheric prompt neutrino flux by an upper limit, obtained through a simultaneous fit of the astrophysical and atmospheric components~\cite{Abbasi:2025rmj}. In earlier analyses, the calculation of Enberg, Reno and Sarcevic~\cite{Enberg:2008te} served as a reference, with an upper limit of 1.06 times their prediction in Ref.~\cite{IceCube:2016umi}, after a reweighting to the H3p primary cosmic ray spectrum~\cite{Gaisser:2011klf}. The latest upper limit is given relative to the prediction of \textsc{Sibyll}-2.3c~\cite{Fedynitch:2018cbl}, and amounts to 2.59 times this prediction, for the baseline model of the astrophysical flux in Ref.~\cite{Abbasi:2025rmj}. Our predictions, which we discuss in Sec.~\ref{sec:flux}, lie well below both limits.

In this work, we calculate the prompt neutrino flux at leading order, making use of the ``dilute-dense'' or ``hybrid'' Colour Glass Condensate (CGC) formalism~\cite{Dumitru:2005gt,Chirilli:2011km,Chirilli:2012jd,Altinoluk:2014eka,Altinoluk:2023hfz}. This approach is applicable in high-energy hadronic collisions where one incoming hadron can be considered dilute, and the other dense. This is the case, for example, in the hadroproduction of forward particles (with large, positive rapidity). The partonic structure of the ``projectile'' hadron is then probed at 
moderate
momentum fractions $x_p$, where it can be considered dilute, while the ``target'' hadron is probed at very small momentum fractions $x_{A}$, where its gluon distribution is very dense. The projectile is then described by its parton distribution functions (PDFs), while the CGC is applied to the target only. In the CGC~\cite{Gelis:2010nm}, the target is modelled by a static collection of colour sources that generate a strong semi-classical gluon field, off which the partons from the projectile scatter. The higher the energy of the collision, the smaller the values of $x_{A}$ that are probed, and the larger the gluon density of the target. The CGC predicts this growth with an evolution equation in $x_{A}$, just like the DGLAP equations predict how the PDFs change with the hard scale $\mu$. When the gluon density becomes large enough, the gluons start to recombine, which slows down its growth. This is known as gluon saturation.

In the case of the prompt neutrino flux, the cosmic ray plays the role of the dilute projectile, which we take to be a nucleon, using the cosmic ray ion superposition hypothesis. The atmospheric nuclei are the dense targets. 
The prompt neutrinos mainly stem from charmed hadrons that carry a sizeable fraction of the energy of the cosmic ray, and are therefore produced at forward rapidities. We calculate the forward production of $D^{0}$, $D^{+}$ and $D_{s}^{+}$ mesons, $\Lambda_{c}^{+}$ baryons, and their antiparticles, whose decays give the prompt neutrinos.

Closely related to our work are the calculation of Ref.~\cite{Enberg:2008te} and its update in Ref.~\cite{Bhattacharya:2016jce}, which are carried out in the dipole picture.\footnote{Ref.~\cite{Bhattacharya:2016jce} also presents calculations in collinear and in $k_{T}$ factorisation, to which the following remarks do not apply.} In this approach, best known from deep-inelastic scattering~\cite{Nikolaev:1990ja,Mueller:1989st}, a gluon from the cosmic ray splits into a charm quark-antiquark pair, which scatters off the target as a colour dipole~\cite{Nikolaev:1994de,Kopeliovich:2002yv}. The same dipoles appear in the hybrid CGC formalism, but our calculation differs from the earlier ones in several respects. First, the dependence of the dipole cross section on $x_{A}$ follows from the evolution equation of the CGC, the Balitsky-Kovchegov (BK) equation~\cite{Balitsky:1995ub,Kovchegov:1999yj}, with an initial condition that is fitted to HERA data. In Ref.~\cite{Enberg:2008te}, on the other hand, this $x_{A}$-dependence is modelled. Of the three dipole cross sections used in Ref.~\cite{Bhattacharya:2016jce}, two are modelled as well, and one is a solution of the BK equation. Second, we keep the momenta of the individual charm quarks, whereas the cross sections in Refs.~\cite{Enberg:2008te,Bhattacharya:2016jce} are integrated over them, such that only the momentum of the pair is known. The energy of the charm quark is then identified with that of the pair, although it is only half as large on average, which increases the flux (Sec.~\ref{sec:earlier}). Finally, keeping the transverse momenta allows us to compare our calculation with the transverse momentum spectra measured by LHCb, whereas the dipole calculation of Ref.~\cite{Bhattacharya:2016jce} is compared with data that are integrated over the transverse momentum.

Our first aim is to generalise and at the same time to test the validity of the dipole approach, that was used in earlier calculations of prompt neutrino fluxes.
In doing this, we put particular emphasis on the kinematic limits where the hybrid CGC approach can be applied.
In Sec.~\ref{sec:earlier}, we reduce our calculation step by step to the one of Ref.~\cite{Enberg:2008te}, by introducing its approximations and inputs, and show how the cross section for $D^{0}$ meson production at forward rapidities is modified. 
The flux of Ref.~\cite{Enberg:2008te} is larger than ours by a factor of 2.4 to 2.7 for neutrino energies $E_{\nu}>10^{4}\,\mathrm{GeV}$ and the same spectrum of primary cosmic rays, partly because the energy of the charm quark is identified with that of the pair. The dipole calculation of Ref.~\cite{Bhattacharya:2016jce} makes the same approximation, but its flux agrees with ours within the uncertainties of both calculations, since other differences have the opposite effect.

Second, we aim to explore the role of the uncertainties associated with various parameters that enter the calculation.
We fit its normalisation to the cross sections for $D^{0}$, $D^{+}$, $D_{s}^{+}$ and $\Lambda_{c}^{+}$ production measured by LHCb in $pp$ and $p\mathrm{Pb}$ collisions, and take the correlations between the uncertainties of the data, as well as between those of the calculation, into account. A CGC calculation with the same partonic cross section was recently compared with a part of these data~\cite{Salazar:2026bmt}. We pay particular attention to the role of fragmentation, for which we use functions that are fitted to the Belle data on $e^{+}e^{-}$ annihilation~\cite{Belle:2024vua,Belle:2017caf}. Up to neutrino energies of $10^{6}\,\mathrm{GeV}$, the nonlinear terms in the small-$x$ evolution and in the cross section turn out to change the prompt neutrino flux by less than the uncertainty of the calculation, once the normalisation of the charmed hadron production cross section is fitted to the LHCb data. At $E_{\nu}=10^{7}\,\mathrm{GeV}$, where the flux mostly comes from energies beyond those of the LHCb data, the effect of these non-linear terms can be larger than this uncertainty.
We finally compare the predictions for prompt neutrino fluxes to those obtained in perturbative QCD by various authors.

The paper is organised as follows. In Sec.~\ref{sec:theory}, we present the theory framework, and in Sec.~\ref{sec:fit} the fits to the LHCb data. Sec.~\ref{sec:xE} contains the energy spectra of charmed hadrons in $p$-Air collisions and their uncertainties. In Sec.~\ref{sec:earlier}, we compare our calculation with earlier ones at small $x$, and in Sec.~\ref{sec:frag_short}, we compare it with a collinear calculation at next-to-leading order. Finally, in Sec.~\ref{sec:flux} we present the resulting prompt neutrino flux, which we compare with other predictions.  We conclude in Sec.~\ref{sec:conclusions}.

\section{Theory framework\label{sec:theory}}
The cross section for hadron production at forward rapidities and high collision energies, $p+A\to H+X$, can be described in the dilute-dense CGC formalism~\cite{Dumitru:2005gt,Altinoluk:2014eka,Altinoluk:2023hfz}. This approach describes the ``projectile'' proton $p$ by collinear PDFs, and the ``target'' proton or nucleus $A$ by the CGC, and is therefore also called the ``hybrid'' approach.
\begin{figure}
    \centering
    \includegraphics[width=1\linewidth]{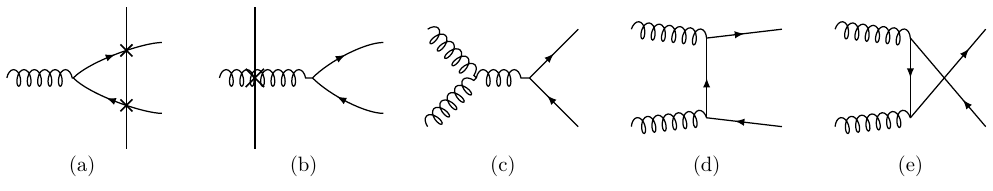}
    \caption{
    The relevant leading-order Feynman diagrams for heavy-quark pair production: (a) and (b) are the ones in the hybrid CGC expression~\eqref{eq:hybrid_schematic}, where the gluons or quarks scatter from the strong colour field of the target, indicated by the vertical line. (c)--(e) are the usual partonic diagrams in the standard collinear picture, in the gluon-gluon channel.}
    \label{fig:diagrams_LO}
\end{figure} 

Applied to the production of a hadron $H$ that contains a heavy quark $Q$, at leading order (LO) in $\aS$, the cross section has the following structure: 
\begin{equation}
    \begin{aligned}
        \sigma_H \Big|_{\mathrm{hybrid}} &\sim g(x_p;\mu^2_F) \otimes \big\langle gA\to Q\bar{Q}\,;\mu^2_R \big\rangle_{Y_F} \otimes D_{Q\to H}(\xi)\;.
    \end{aligned}
    \label{eq:hybrid_schematic}
\end{equation}
The physical picture is the following: the projectile proton breaks up in the collision, and one of its gluons, carrying a fraction $x_p$ of its light-cone momentum, takes part in the hard scattering. The gluon structure of the proton is encoded in the PDF $g(x_p;\mu^2_F)$, which is a function of $x_p$ and of the factorisation scale $\mu_F$. This incoming gluon splits perturbatively into a heavy quark-antiquark pair, and scatters off the semi-classical gluon field of the target. Due to Lorentz contraction, this field appears as a localised shockwave, which the projectile crosses in a much shorter time than the timescale of the splitting. Moreover, due to time dilation, the field is frozen during the interaction. Therefore, the gluon splits either before or after the shockwave, such that either the quark-antiquark pair or the gluon itself scatters, as depicted in Figs.~\ref{fig:diagrams_LO} (a) and (b), respectively. This is encoded in the structure:
\begin{equation}
    \begin{aligned}
        \big\langle gA\to Q\bar{Q}\,;\mu^2_R \big\rangle_{Y_F} &= \int\mathcal{D}\alpha\;\mathcal{W}_{Y_F}[\alpha]\;\big|gA[\alpha]\to Q\bar{Q}\,;\mu^2_R\big|^2\;,
    \end{aligned}
    \label{eq:CGC_weight}
\end{equation}
where $\mu_R$ is the renormalisation scale that enters through the coupling. The above ``target average'' contains the perturbative splitting $g\to Q\bar{Q}$ as well as the interaction with the shockwave in a frozen colour configuration $\alpha$. The probability density for the target to be in such a configuration is $\mathcal{W}_{Y_F}[\alpha]$, a function of the rapidity factorisation scale $Y_F$, which plays a role similar to that of the factorisation scale $\mu_F$ in the PDF of the projectile. Therefore, the target average~\eqref{eq:CGC_weight} encodes \emph{both} the perturbative hard part of the cross section and the non-perturbative gluon structure of the target hadron. Finally, the hadronisation of the heavy quark into the hadron under consideration is encoded in the fragmentation function (FF) $D_{Q\to H}(\xi)$, where $\xi$ is the momentum fraction of the quark carried over to the hadron. For a massive quark, it does not depend on a factorisation scale (Sec.~\ref{subsec:hadron_structure}).

The hybrid CGC approach in Eqs.~\eqref{eq:hybrid_schematic} and~\eqref{eq:CGC_weight} can be contrasted with the more conventional one in collinear factorisation, here in the dominant gluon-gluon channel:
\begin{equation}
    \begin{aligned}
        \sigma_H \Big|_{\mathrm{coll}} &\sim g(x_p;\mu^2_F) \otimes g(x_A;\mu^2_F) \otimes \hat{\sigma}_{gg\to Q\bar{Q}}(x_p,x_A;\mu^2_R,\mu^2_F) \otimes D_{Q\to H}(\xi)\;.
    \end{aligned}
    \label{eq:collinear}
\end{equation}
In the formula above, the hard, partonic cross section $\hat{\sigma}$ decouples from the parton structure of the involved hadrons. The latter is entirely contained in universal PDFs and an FF, and the Feynman diagrams to calculate the former at LO are shown in Figs.~\ref{fig:diagrams_LO} (c)-(e).

A first difference between the cross section~\eqref{eq:hybrid_schematic} in the hybrid CGC approach and~\eqref{eq:collinear} in collinear factorisation is the scale evolution. In the collinear formula, the gluon from the target comes from a PDF $g(x_A;\mu^2_F)$, where $x_A$ is the fraction of the momentum of the target that this gluon carries and $\mu_F$ the 
\emph{factorisation scale}. The PDFs evolve from a starting scale $\mu_0\sim1\,\mathrm{GeV}$ to $\mu_F$ through the DGLAP equations, which resum powers of $\alpha_s\ln(\mu^2_F/\mu^2_0)$. 
In the CGC, on the other hand, there is no momentum fraction $x_A$: in the eikonal approximation, the projectile scatters off the gluon field of the target \emph{as a whole}, and not off a single gluon with a given momentum. Instead, the weight $\mathcal{W}_{Y}[\alpha]$, and hence the target average, depends on the \emph{rapidity scale} $Y$. It evolves from a starting value $Y_0$ to the rapidity factorisation scale $Y_F$, which resums powers of $\alpha_s(Y_F-Y_0)$. In the large-$N_c$ limit, where $N_c$ is the number of colours,
this evolution is described by the Balitsky-Kovchegov (BK) equation. It generates the growth of the gluon density with $Y$, while the initial condition at $Y_0$ is non-perturbative and has to be fitted to data. Like its collinear analogue $\mu_F$, the value of $Y_F$ is a choice, since it is not fixed by the theory. We discuss it in Sec.~\ref{subsec:parameters}. 

A second important difference, closely related to the first, is the description of the target. In Eq.~\eqref{eq:collinear}, its gluon structure is parametrised by the gluon PDF, which factorises from the rest of the cross section. This factorisation is valid at leading ``twist'', i.e.\ up to corrections suppressed by powers of $\LQCD^2/\mu^2$, with $\mu$ the hard scale of the process. 
These corrections include multiple parton scattering, which introduces higher-twist correlators that are not taken into account in leading-twist collinear factorisation. The CGC formalism, however, resums to all orders the higher-twist contributions that are enhanced by the gluon density of the target, i.e.\ the multiple scatterings off the target, in the eikonal approximation. The justification for this is that the target nucleon or nucleus features a dynamical ``saturation scale'' $Q_s(Y)$ which, like the gluon density, grows with $Y$, and increases with the thickness of the nucleus, with $Q_s^2\propto A^{1/3}$ for large nuclei. At forward rapidities, where $Y$ is large, the relevant powers are $Q_s^2/\mu^2$ which, in contrast to $\LQCD^2/\mu^2$, are not small anymore and must be resummed. Despite this fundamental difference with collinear factorisation, the dependence on the target is universal: the target average~\eqref{eq:CGC_weight} can be written in terms of correlators of Wilson lines. In the large-$N_c$ limit, those relevant for our process are dipoles, the same ones that appear in deep-inelastic scattering at small $x$, and for the proton they can be extracted from HERA data.

In this work, we will use the hybrid CGC approach to compute the forward charmed-hadron cross section. One important change we make with respect to the usual approach is using a transverse-momentum dependent (TMD) PDF for the gluon distribution of the projectile proton. In contrast to the usual gluon PDF $g(x_p;\mu_F^2)$, the gluon TMD PDF $f_1^g(x_p,p_T;\mu_F^2)$ also contains the distribution of transverse momentum $p_T$ of the gluon, intrinsic but also obtained through initial-state radiation up to the scale $\mu_F$. This matters at low transverse momenta of the produced hadron, where most of the data lie, and where the transverse momentum of the incoming gluon is comparable to the one of the heavy quark. 
As we show at the beginning of Sec.~\ref{sec:xE}, the TMD PDF is needed to describe the $p_{T}$ spectra at low $p_{T}$, but hardly affects the normalisation.

\subsection{Partonic cross section}
We study the process $p(p_{p})+p(p_{A})\to Q+\bar{Q}+X$ at forward rapidities, where
$p_{p}$ is the momentum of the projectile proton, and $p_{A}$ the one of the target proton. The squared centre-of-mass energy per nucleon pair is denoted $s=(p_{p}+p_{A})^{2}$. We work in the eikonal approximation of the CGC, where the target is described by its small-$x$ gluon field. The channels $q\bar{q}$ and $qg$, which are part of the NLO calculation in collinear factorisation, therefore do not appear in our LO calculation: they enter either at higher orders in $\alpha_s$, or as subeikonal corrections, suppressed by a power of $1/s$. We estimate their size in Sec.~\ref{subsec:prosa}.

It is very convenient to use light-cone (LC) coordinates, defined as $x^{\pm}\equiv (x^0\pm x^3)/\sqrt{2}$, and we work in a frame where $p_p=(p^+_p,0,\mathbf{0})$ and $p_A=(0,p^-_A,\mathbf{0})$, writing transverse coordinates or momenta always in bold and directly in Euclidean space. At the leading
order (LO), the partonic subprocess is $g(p)+A\to Q(p_{1})+\bar{Q}(p_{2})$, where $A$ stands for the shockwave in a fixed colour configuration $\alpha$. Here, the gluon from the projectile has no transverse momentum: $p=(p^{+},0,\mathbf{0})$. We include its transverse momentum in the next subsection.

At LO and in the large-$N_{c}$ limit,
the partonic cross section is given
by~\cite{Blaizot:2004wv,Fujii:2006ab,Fujii:2013yja,Altinoluk:2015vax}:
\begin{equation}
\begin{aligned}\frac{\mathrm{d}\hat{\sigma}_{Q\bar{Q}}}{\mathrm{\mathrm{d}}z\mathrm{d}\bar{z}\mathrm{d}^{2}\mathbf{p}_{1}\mathrm{d}^{2}\mathbf{p}_{2}} & =\frac{\alpha_{s}(\mu^{2}_{R})}{2}\frac{N_{c}}{2C_{F}}\,\delta(1-z-\bar{z})\int_{\mathbf{x},\mathbf{x}',\mathbf{y},\mathbf{y}'}e^{i\mathbf{p}_{1}\cdot(\mathbf{x}'-\mathbf{x})}e^{i\mathbf{p}_{2}\cdot(\mathbf{y}'-\mathbf{y})}\\
 & \times\mathcal{H}(z,\mathbf{x}-\mathbf{y},\mathbf{x}'-\mathbf{y}')\Big[S(\mathbf{x},\mathbf{x}';\alpha)\,S(\mathbf{y}',\mathbf{y};\alpha)\\
 &-S(\mathbf{x},z\mathbf{x}'+\bar{z}\mathbf{y}';\alpha)\,S(z\mathbf{x}'+\bar{z}\mathbf{y}',\mathbf{y};\alpha)\\
 & -S(z\mathbf{x}+\bar{z}\mathbf{y},\mathbf{x}';\alpha)\,S(\mathbf{y}',z\mathbf{x}+\bar{z}\mathbf{y};\alpha)\\
 &+S(z\mathbf{x}'+\bar{z}\mathbf{y}',z\mathbf{x}+\bar{z}\mathbf{y};\alpha)\,S(z\mathbf{x}+\bar{z}\mathbf{y},z\mathbf{x}'+\bar{z}\mathbf{y}';\alpha)\Big]\;,
\end{aligned}
\label{eq:LOQQbar}
\end{equation}
where we have defined the momentum fractions:
\begin{equation}
z\equiv\frac{p^{+}_{1}}{p^{+}}=\frac{p^{+}_{1}}{p^{+}_{1}+p^{+}_{2}}\quad\mathrm{and}\quad\bar{z}\equiv1-z=\frac{p^{+}_{2}}{p^{+}}\;.
\end{equation}
The integrals in~\eqref{eq:LOQQbar}, written compactly as $\int_{\mathbf{x}}\equiv\int\mathrm{d}^{2}\mathbf{x}/(2\pi)^{2}$, run over the transverse coordinates $\mathbf{x}$ and $\mathbf{y}$ of the heavy quark and the heavy antiquark, in the amplitude, and their counterparts $\mathbf{x}'$ and $\mathbf{y}'$ in the complex-conjugate amplitude. The hard part $\mathcal{H}$ encodes the perturbative splitting $g\to Q\bar{Q}$, as a function of the plus-momentum fraction $z$ and the transverse dipole sizes $\mathbf{r}=\mathbf{x}-\mathbf{y}$ and $\mathbf{r}'=\mathbf{x}'-\mathbf{y}'$ in the amplitude and the complex-conjugate amplitude:
\begin{equation}
\begin{aligned}\mathcal{H}(z,\mathbf{r},\mathbf{r}') & =8\pi^{2}\bigg[(z^2+\bar{z}^2)\frac{\mathbf{r}\cdot\mathbf{r}'}{|\mathbf{r}||\mathbf{r}'|}m^{2}_{Q}\mathrm{K}_{1}(m_{Q}|\mathbf{r}|)\mathrm{K}_{1}(m_{Q}|\mathbf{r}'|)\\
&+m^{2}_{Q}\mathrm{K}_{0}(m_{Q}|\mathbf{r}|)\mathrm{K}_{0}(m_{Q}|\mathbf{r}'|)\bigg]\;.\end{aligned}
\end{equation}

Finally, the objects in the square brackets in Eq.~\eqref{eq:LOQQbar} are colour dipoles in the fundamental
representation:
\begin{equation}
\begin{aligned}S(\mathbf{x},\mathbf{x}';\alpha) & \equiv\frac{1}{N_{c}}\mathrm{Tr}(U_{\mathbf{x}}U^{\dag}_{\mathbf{x}'})[\alpha]\;,\end{aligned}
\label{eq:dipole}
\end{equation}
where $U_{\mathbf{x}}$ is the Wilson line of a quark that crosses the shockwave at the transverse position $\mathbf{x}$, $U^\dagger_{\mathbf{x}'}$ its Hermitian conjugate at the position $\mathbf{x}'$, while $\alpha$ denotes the fixed colour configuration of the shockwave.  

The four terms in the square brackets in Eq.~\eqref{eq:LOQQbar} correspond to the first two diagrams of Fig.~\ref{fig:diagrams_LO} and their interference. In the first term, the quark-antiquark pair crosses the shockwave in both the amplitude and the complex-conjugate amplitude, i.e.\ diagram (a) squared. In the last term, the gluon crosses it, at the transverse position $z\mathbf{x}+\bar{z}\mathbf{y}$ of the pair, i.e.\ diagram (b) squared. The two middle terms are the interference of (a) and (b). 

\subsection{Hadronic cross section}
To obtain the $pp\to HX$ cross section, we first average over the colour configurations of the shockwave in Eq.~\eqref{eq:LOQQbar} with a weight that encodes the target structure~\eqref{eq:CGC_weight}:
\begin{equation}
\frac{\mathrm{d}\hat{\sigma}_{Q\bar{Q}}}{\mathrm{\mathrm{d}}z\mathrm{d}\bar{z}\mathrm{d}^{2}\mathbf{p}_{1}\mathrm{d}^{2}\mathbf{p}_{2}} \to \bigg\langle \frac{\mathrm{d}\hat{\sigma}_{Q\bar{Q}}}{\mathrm{\mathrm{d}}z\mathrm{d}\bar{z}\mathrm{d}^{2}\mathbf{p}_{1}\mathrm{d}^{2}\mathbf{p}_{2}}\bigg\rangle_{Y_F}\;,
\end{equation}
where $Y_F$ is the rapidity factorisation scale. In the cross section, Eq.~\eqref{eq:LOQQbar}, the dependence on the target appears only through products of two dipoles. In the large-$N_{c}$ limit, the average of a product of two dipoles factorises into the product of their averages, $\langle S\,S\rangle_{Y}=\langle S\rangle_{Y}\langle S\rangle_{Y}$, with
\begin{equation}
\begin{aligned}\big\langle S(\mathbf{x},\mathbf{x}')\big\rangle_Y  
&=\int\mathcal{D}\alpha\;\mathcal{W}_{Y}[\alpha] \frac{1}{N_{c}}\mathrm{Tr}(U_{\mathbf{x}}U^{\dag}_{\mathbf{x}'})[\alpha]\;.
\end{aligned}
\label{eq:dipole_average}
\end{equation} 
The cross section then only depends on the gluonic structure of the target through combinations of the forward quark-dipole amplitude:
\begin{equation}
\begin{aligned}N(\mathbf{r},\mathbf{b};Y) & \equiv 1-\langle S(\mathbf{x},\mathbf{y})\rangle_{Y}\;,\end{aligned}
\label{eq:N_amp}
\end{equation}
as a function of the dipole size $\mathbf{r}\equiv\mathbf{x}-\mathbf{y}$ and the impact parameter
$\mathbf{b}\equiv\frac{\mathbf{x}+\mathbf{y}}{2}$. This amplitude tends to zero with vanishing dipole sizes $r\equiv|\mathbf{r}|\to 0$. For dipole sizes much larger than the inverse of the saturation scale $r\gg 1/Q_s$, it reaches a maximum value of one: the so-called black disc limit. 
The next step is to integrate the heavy antiquark out:
\begin{equation}
\frac{\mathrm{d}\sigma_{Q}}{\mathrm{d}z\mathrm{d}^{2}\mathbf{p}_{1}}=\int\mathrm{d}\bar{z}\,\mathrm{d}^{2}\mathbf{p}_{2}\,\Theta(Y_F-Y_0)\,\bigg\langle\frac{\mathrm{d}\hat{\sigma}_{Q\bar{Q}}}{\mathrm{d}z\mathrm{d}\bar{z}\mathrm{d}^{2}\mathbf{p}_{1}\mathrm{d}^{2}\mathbf{p}_{2}}\bigg\rangle_{Y_F}\;.
\label{eq:sigma_Q}
\end{equation}
The step function is needed because the target average is only defined for $Y_F\geq Y_0$: the rapidity factorisation scale cannot be lower than the scale of the initial condition of the evolution. Note that $Y_F$ depends on $\mathbf{p}_2$, as well as on $z$, $\mathbf{p}_1$ and $x_p$, 
through our scale choice (see Sec.~\ref{subsec:parameters}).

The full hadronic cross section is now obtained by convolving with the gluon TMD PDF $f^{g}_{1}(x_{p},p_\perp;\mu^{2}_{F})$ and the fragmentation function.
This yields:
\begin{equation}
\begin{aligned}\frac{\mathrm{d}\sigma_{H}}{\mathrm{d}y_{H}\mathrm{d}^{2}\mathbf{p}_{H}} & =\int\frac{\mathrm{d}\xi}{\xi^{2}}D_{Q\to H}(\xi)\int\mathrm{d}z\,x_{p}\int\frac{\mathrm{d}^{2}\mathbf{p}_{1}}{z^{2}}f^{g}_{1}\Big(x_{p},\frac{|\mathbf{p}_{H}/\xi-\mathbf{p}_{1}|}{z};\mu^{2}_{F}\Big)\frac{\mathrm{d}\sigma_{Q}}{\mathrm{d}z\mathrm{d}^{2}\mathbf{p}_{1}}\;,\end{aligned}
\label{eq:sigma_D}
\end{equation}
where $\xi$ is the fraction of the momentum of the heavy quark that the produced hadron carries, and $x_{p}\equiv p^+/p_p^+=m_{HT}e^{y_{H}}/(\xi z\sqrt{s})$, with $m^{2}_{HT}=m^{2}_{H}+\mathbf{p}^{2}_{H}$ and $m_{H}$ the mass of the produced hadron. 

The cross section for the antihadron $\bar{H}$ is identical, because the partonic cross section~\eqref{eq:LOQQbar}, after the average over the target, is symmetric under the exchange of the quark and the antiquark, and because charge conjugation symmetry equates the fragmentation functions, $D_{\bar{Q}\to\bar{H}}=D_{Q\to H}$. 

\subsection{Parametrising the hadronic structure\label{subsec:hadron_structure}}
For the gluon TMD PDF, we take the NNLL fit to LHCb $J/\psi$-pair data of Ref.~\cite{Boer:2026nnll}, in the version with theory constraints in $b_{T}$ space (Sec.~5 of that reference). This fit does not provide the normalisation, which we fix by replacing:\footnote{This is an ad-hoc prescription, since a TMD PDF does not map onto its collinear counterpart when integrating over transverse momentum. For our purposes it works: the TMD PDF only determines the distribution in the transverse momentum of the gluon, while the dependence on $x_{p}$ and $\mu_{F}$ of the integrated distribution is that of the collinear PDF.}
\begin{equation}
f^{g}_{1}(x_{p},|\mathbf{p}|;\mu^{2}_{F})\to g(x_{p};\mu^{2}_{F})\frac{f^{g}_{1}(x_{p},|\mathbf{p}|;\mu^{2}_{F})}{\int\mathrm{d}^{2}\mathbf{p}'\,f^{g}_{1}(x_{p},|\mathbf{p}'|;\mu^{2}_{F})}\;.
\label{eq:norm_TMDPDF}
\end{equation}
We take the gluon PDF $g$ from the three-flavour CT18NLO set~\cite{Hou:2019efy}. Note that a TMD PDF depends not only on the factorisation scale, but also on the Collins-Soper scale $\zeta$, which we fix by the standard choice $\zeta=\mu^2_F$~\cite{Aybat:2011zv,Boer:2026nnll}. 

The information about the partonic structure of the target nucleon (or nucleus) is contained in the target averages over the colour dipoles in Eq.~\eqref{eq:LOQQbar}. We make the assumption of azimuthal symmetry, writing:
\begin{equation}
\begin{aligned}N(\mathbf{r},\mathbf{b};Y) &= N(r,b;Y)\;,\end{aligned}
\end{equation}
where $r\equiv|\mathbf{r}|$ and $b\equiv|\mathbf{b}|$. 

For the dipole amplitude $N(r,b;Y)$ at the initial scale $Y=Y_0=0$, we take the functional form and the parameters of the MV$^{e}$ fit of Ref.~\cite{Lappi:2013zma} to HERA data~\cite{H1:2009pze}. For a proton target, this amplitude is independent of $b$:
\begin{equation}
N(r;Y=0)=1-\exp\bigg[-\frac{r^{2}Q^{2}_{s0}}{4}\ln\Big(\frac{1}{r\Lambda_{\mathrm{QCD}}}+e_{c}\,e\Big)\bigg]\;,\label{eq:MVe}
\end{equation}
where $Q^{2}_{s0}=0.060\,\mathrm{GeV}^{2}$, $\Lambda_{\mathrm{QCD}}=0.241\,\mathrm{GeV}$ and $e_{c}=18.9$. Since the amplitude does not depend on the impact parameter, the integral over $\mathbf{b}$ gives the transverse area $\sigma_{0}/2=16.36\,\mathrm{mb}$ from the same fit. As in Ref.~\cite{Lappi:2013zma}, we evolve this initial condition from $Y_0=0$ to $Y_F$, with the BK equation~\cite{Balitsky:1995ub,Kovchegov:1999yj} and the running-coupling kernel of Ref.~\cite{Balitsky:2006wa} (see also Ref.~\cite{Albacete:2007yr}). Inside the evolution kernel, the strong coupling is a function of the dipole size~$r$:
\begin{equation}
\alpha_s(r^2)=\frac{12\pi}{(33-2n_f)\ln\Big(\frac{4 C^2}{r^2 \Lambda_{\mathrm{QCD}}^2}\Big)}\;,
\label{eq:dipole_coupling}
\end{equation}
with $n_f=3$. Here, $C$ is an additional fit parameter~\cite{Albacete:2010sy}, with value
$C^{2}=7.2$ according to
the fit of Ref.~\cite{Lappi:2013zma}. We also follow the same procedure as in that work to avoid the Landau pole, by freezing the coupling to the value $\alpha_{s}=0.7$ for $r>1.6\,\mathrm{fm}$.

For a nucleus with mass number $A$, we continue to follow Ref.~\cite{Lappi:2013zma}, in which the optical Glauber approach~\cite{Armesto:2002ny,Kowalski:2003hm,Kowalski:2007rw} is used to obtain the initial condition at impact parameter $b$:
\begin{equation}
N_{A}(r,b;Y=0)=1-\exp\bigg[-A\,T_{A}(b)\frac{\sigma_{0}}{2}\frac{r^{2}Q^{2}_{s0}}{4}\ln\Big(\frac{1}{r\Lambda_{\mathrm{QCD}}}+e_{c}\,e\Big)\bigg]\;,\label{eq:Glauber}
\end{equation}
where $T_{A}(b)$ is the thickness function of the nucleus, normalised to unity. 
In the BK equation, we neglect the difference between the impact parameters of the parent and the daughter dipoles, which is justified for dipoles much smaller than the nucleus. For every value of $b$, $N_{A}(r,b;Y)$ is then evolved separately, such that $b$ enters only through the initial condition. The cross section is integrated over $\mathbf{b}$ after the evolution.

For a lead nucleus, we take a Woods-Saxon distribution of nucleons~\cite{Woods:1954zz} with radius $R_{A}=(1.12A^{1/3}-0.86A^{-1/3})\,\mathrm{fm}$ and diffuseness $0.54\,\mathrm{fm}$. The quantity $\lambda(b)\equiv A\,T_{A}(b)\,\sigma_{0}/2$ is the number of nucleons that the projectile encounters along its path through the nucleus, within the transverse area $\sigma_{0}/2$ of the proton. In the periphery, where $\lambda(b)$ is smaller than one, the projectile scatters off at most one nucleon. There, we use instead the proton cross section multiplied by $\lambda(b)$.

Air is treated as a mixture of nitrogen, oxygen and argon nuclei, in the proportions of their atoms in dry air
(78.4\%, 21.0\% and 0.5\%, with mean mass number $\langle A\rangle=14.54$), and the cross section is averaged over the three. For
$^{14}$N and $^{16}$O, we take the harmonic-oscillator charge densities determined from elastic electron
scattering~\cite{DeVries:1987atn}, while for $^{40}$Ar we take the Woods-Saxon distribution above with $A=40$.

For the fragmentation of a charm quark into a charmed hadron $H=D^{0},D^{+},D_{s}^{+},\Lambda_{c}^{+}$, we parametrise the FF with the Bowler function~\cite{Bowler:1981sb}:
\begin{equation}
\begin{aligned}
D_{Q\to H}(\xi)&=f_{H}\,\mathcal{N}_{H}\,\xi^{-(1+\alpha_{H})}(1-\xi)^{\beta_{H}}e^{-\alpha_{H}/\xi}\;,\\
\int^{1}_{0}\mathrm{d}\xi\,D_{Q\to H}(\xi)&=f_{H}\;,
\end{aligned}
\label{eq:Bowler}
\end{equation}
where $f_{H}$ is the fragmentation fraction of the charm quark into the hadron $H$, $\mathcal{N}_{H}$ follows from the normalisation, and $\alpha_{H}$ and $\beta_{H}$ determine the shape. For each hadron, we separately fit the parameters $\alpha_{H}$ and $\beta_{H}$ to the first six moments of the momentum spectrum of that hadron, measured by Belle in $e^{+}e^{-}$ annihilation~\cite{Belle:2024vua,Belle:2017caf}. For this purpose, we convolve the FF with the cross section for $e^{+}e^{-}\to Q\bar{Q}$ at next-to-leading order (NLO), with the exact dependence on $m_{Q}$~\cite{Nason:1993xx}, as was done in Ref.~\cite{Nason:1999zj} for $D^{*}$ mesons. Since the charm quark is massive, there are no collinear divergences to be absorbed into the FF. The FF therefore does not depend on a factorisation scale, and we use the same function in hadronic collisions.

The results are given in Table~\ref{tab:ff}. We fit moments rather than the bins of the spectra, as in Ref.~\cite{Cacciari:2002pa}, since the cross sections in hadronic collisions depend on the FF mainly through its low moments~\cite{Cacciari:2002pa,Cacciari:2005uk}. The high-energy neutrino flux, for example, is approximately proportional to $\langle\xi^{\gamma-1}\rangle$, where $\gamma\approx3$ is the slope of the spectrum of the primary cosmic rays above the knee (Sec.~\ref{subsec:pair}). Moreover, the low moments are less sensitive to the endpoints of the spectrum, where the NLO cross section at fixed order is not reliable~\cite{Nason:1999zj}. The fitted fragmentation functions reproduce the six moments within 0.3\%. The shape of the spectra is described less precisely, with average deviations of 4 to 16\% in the region between 30\% and 90\% of the maximum hadron momentum, depending on the species.

As the uncertainty of the FF, we take the variations of $\pm1\sigma$ along the two eigenvectors of the covariance matrix of $\alpha_{H}$ and $\beta_{H}$. This is the uncertainty of the data only. The variation of $\mu_{R}$ by a factor of two in the NLO cross section changes $\langle\xi^{2}\rangle$ by $-3\%$ to $+5\%$. Added in quadrature, this would change the uncertainty of the neutrino flux in Sec.~\ref{sec:flux} by less than 1\%, and we neglect it.

For the fragmentation fractions, we take the averages of the $e^{+}e^{-}$ measurements at $\sqrt{s}\approx10.5\,\mathrm{GeV}$ of Ref.~\cite{Lisovyi:2015uqa}. We rescale them to the branching fractions of the PDG 2026~\cite{ParticleDataGroup:2026mpi}, and renormalise them such that the fractions of all weakly decaying charm hadrons, including the $\Xi_{c}$ and $\Omega_{c}$ baryons, sum to one.\footnote{As an approximation, we only use the branching fraction of the main decay channel of each hadron. The uncertainties of the averages range from 2\% for $D^{0}$ to 10\% for $\Lambda_{c}^{+}$.} This gives $f_{D^{0}}=0.584$, $f_{D^{+}}=0.272$, $f_{D_{s}^{+}}=0.070$ and $f_{\Lambda_{c}^{+}}=0.065$.

\begin{table}[t]
\centering
\begin{tabular}{lccc}
\hline
 & $\alpha_{H}$ & $\beta_{H}$ & $\langle\xi\rangle$\\
\hline
$D^{0}$ & $7.4\pm0.3$ & $1.06\pm0.05$ & $0.692\pm0.003$\\
$D^{+}$ & $6.8\pm0.5$ & $0.82\pm0.05$ & $0.701\pm0.004$\\
$D_{s}^{+}$ & $9.3\pm3.4$ & $0.57\pm0.21$ & $0.749\pm0.019$\\
$\Lambda_{c}^{+}$ & $13.0\pm0.4$ & $2.10\pm0.05$ & $0.696\pm0.001$\\
\hline
\end{tabular}
\caption{Parameters of the Bowler functions~\eqref{eq:Bowler}, fitted to the Belle data, and the mean momentum fraction $\langle\xi\rangle$ for each charmed hadron. The correlation coefficient of $\alpha_{H}$ and $\beta_{H}$ is between 0.8 and 0.99, depending on the species.\label{tab:ff}}
\end{table}

\subsection{Free parameters, scales, and uncertainties \label{subsec:parameters}}
We list here the free parameters and scale choices of our calculation. 

For the charm mass, we fix a pole mass value $m_{Q}=1.5\,\mathrm{GeV}$, and vary it between 1.3 and 1.7$\,\mathrm{GeV}$, spanning the range from approximately the $\overline{\mathrm{MS}}$ mass value (at LO the pole mass value coincides with the  $\overline{\mathrm{MS}}$ one) to the pole mass value obtained by a two loop conversion from the $\overline{\mathrm{MS}}$ mass~\cite{ParticleDataGroup:2026mpi}. The variation of the mass is thus an estimate of the missing higher orders in the conversion from one renormalisation scheme to the other. 

We set the hard scale of our process equal to the transverse mass of the produced charm quark:
\begin{equation}
\mu^{2}=m^{2}_{Q}+\mathbf{p}_{H}^2/\xi^2\;.\label{eq:scales}
\end{equation}
The running coupling in the hard part of the cross section is evaluated at the renormalisation scale $\mu_R$, at two-loop accuracy with three flavours and the initial condition $\alpha_{s}(M_Z)=0.106$ of the three-flavour CT18NLO set~\cite{Hou:2019efy}. 

The collinear PDF and the gluon TMD PDF 
(for its normalisation, see Eq.~\eqref{eq:norm_TMDPDF}) are evaluated at the factorisation scale $\mu_F$. 
The three-flavour CT18NLO PDF set is not accompanied by eigenvectors from which PDF uncertainties can be determined. For the longitudinal momentum fractions and scales of interest in this work, the difference between the central three-flavour and five-flavour CT18NLO PDFs remains below 10\%. We therefore evaluate an approximate PDF uncertainty with the 58 eigenvectors of the five-flavour set. Although this procedure is not rigorous, it provides a rough estimate of the uncertainties associated with the PDFs in our calculation. We quote it at 68\% confidence level (Sec.~\ref{subsec:chi2}). For the TMD PDF, we vary the non-perturbative parameters $A$ and $B$ of the fit of Ref.~\cite{Boer:2026nnll}, one at a time, by their uncertainties.

We set the renormalisation and factorisation scales equal to the hard scale: $\mu_R\!=\!\mu_F\!=\!\mu$, and vary them with the standard seven-point prescription, to estimate the missing higher orders in the partonic cross section and in the evolution of the projectile.

Scales that fall below $m_{Q}$ are set equal to $m_{Q}$. For small enough $|\mathbf{p}_H|/\xi$, the variation towards lower scales is therefore smaller than a factor of two.

The rapidity factorisation scale $Y_F$ is fixed by the choice:
\begin{equation}
Y_F=\ln \frac{x_0}{x_A}\;,
\label{eq:YF_choice}
\end{equation}
where $x_0=0.01$ is the value of $x$ at which the initial condition of Ref.~\cite{Lappi:2013zma} is imposed. We calculate $x_{A}$ according to its value in the dilute limit of the CGC, where the shockwave can be approximated by a single virtual gluon:
\begin{equation}
\begin{aligned}x_{A} & =\frac{p^{-}_{1}+p^{-}_{2}}{p^{-}_{A}}=\frac{m^{2}_{T1}/z+m^{2}_{T2}/\bar{z}}{x_{p}s}\;,\end{aligned}
\label{eq:xA_LO}
\end{equation}
in terms of the transverse masses $m^{2}_{Ti}=m^{2}_{Q}+\mathbf{p}^{2}_{i}$ of the heavy quarks, neglecting the transverse momentum of the projectile gluon. 
For a back-to-back pair, i.e.\ for $\mathbf{p}_{2}=-\mathbf{p}_{1}$, this expression becomes $x_{A}=m^{2}_{T1}/(z\bar{z}x_{p}s)$, which we call the ``back-to-back'' value of $x_{A}$. 

We vary $Y_F$ by $\pm\ln2$, i.e.\ $x_A$ by a factor of two, to estimate the missing higher orders in the small-$x$ evolution of the target.

The parameter $C^{2}$ of the BK kernel is varied by a factor of two in both directions, i.e.\ between $3.6$ and $14.4$. For comparison, the fits of Ref.~\cite{Lappi:2013zma} with the MV and MV$^{\gamma}$ initial conditions, instead of MV$^{e}$, give $C^{2}=14.5$ and 6.35.

Finally, we multiply the cross section~\eqref{eq:sigma_D} of each charmed hadron with a constant prefactor $K_{H}$. This factor absorbs part of the missing higher-order perturbative corrections, as well as the uncertainty of the transverse area $\sigma_{0}/2$ of the proton, and any departure of the fragmentation fraction $f_{H}$ in hadronic collisions from its value in $e^{+}e^{-}$ annihilation. We will fit $K_{H}$ for $D^{0}$, $D^{+}$, $D_{s}^{+}$ and $\Lambda_{c}^{+}$ hadrons to LHCb data in Sec.~\ref{sec:fit}.

In summary, we estimate the missing higher orders with the seven-point variation of $\mu_R$ and $\mu_F$, and with the variations of $Y_F$ and of the charm-quark pole mass value. In addition, we propagate the uncertainties of the inputs: the PDF (its Hessian eigenvectors), the non-perturbative parameters of the TMD PDF ($\pm1\sigma$), the FFs ($\pm1\sigma$ along their eigenvectors), and the parameter $C^{2}$. We fit $K_{H}$ again for each choice of $\mu_R$ and $\mu_F$, but keep it at its central value for all other variations, such that the effect of the latter on the normalisation is part of the uncertainty. The exception is the TMD PDF. Since the transverse momentum of the gluon is integrated out in the energy spectra of Sec.~\ref{sec:xE}, its variation affects them only through the fit of $K_{H}$, which we therefore repeat.
The initial condition~\eqref{eq:Glauber} for the nucleus follows from the one for the proton and from the density of nucleons in the nucleus. It has no parameters fitted to nuclear data, and we do not include a variation of it in the uncertainty. 

\section{Fitting the normalisations\label{sec:fit}}

\subsection{Data selection\label{subsec:data}}

We fit the four constants $K_{D^{0}}$, $K_{D^{+}}$, $K_{D_{s}^{+}}$ and $K_{\Lambda_{c}^{+}}$ of Sec.~\ref{subsec:parameters} to the cross sections for inclusive prompt charmed hadron
production measured by LHCb at forward rapidity, in bins of the transverse momentum $p_{T}$ and the rapidity $y$ of the hadron, for each hadron and its antiparticle together. The data sets are:
\begin{itemize}
\item $D^{0}$, $D^{+}$ and $D_{s}^{+}$ in $pp$ collisions at $\sqrt{s}=5.02$, 7 and 13$\,\mathrm{TeV}$~\cite{LHCb:2016ikn,LHCb:2013xam,LHCb:2015swx}, for $2<y<4.5$, and in $p\mathrm{Pb}$ collisions at $\sqrt{s_{NN}}=5.02\,\mathrm{TeV}$~\cite{LHCb:2017yua,LHCb:2023kqs} and 8.16$\,\mathrm{TeV}$~\cite{LHCb:pPb8,LHCb:2023rpm}, for $1.5<y^{*}<4$. Here, $y^{*}$ is the rapidity in the nucleon-nucleon centre-of-mass frame, positive in the direction of the proton.
We use the bins of LHCb, up to $p_{T}=10\,\mathrm{GeV}$ (8$\,\mathrm{GeV}$ at $\sqrt{s}=7\,\mathrm{TeV}$).\footnote{Some of the data sets extend to larger $p_{T}$, but these bins contain less than 0.5\% of the measured cross section. There, a calculation at LO, with FFs that do not evolve with the scale, is not expected to hold. Indeed, for $D^{0}$ mesons at $13\,\mathrm{TeV}$ and $10<p_{T}<11\,\mathrm{GeV}$, our result with the fitted $K_{D^{0}}$ lies above the data by a factor of about 1.4, which increases further with increasing $p_{T}$. The high $p_T$ region is of negligible relevance for prompt neutrino fluxes.}
\item $\Lambda_{c}^{+}$ in $p\mathrm{Pb}$ collisions at 5.02$\,\mathrm{TeV}$~\cite{LHCb:2018weo}, for $1.5<y^{*}<4$ and $2<p_{T}<10\,\mathrm{GeV}$, and in $pp$ collisions at 7$\,\mathrm{TeV}$~\cite{LHCb:2013xam}, in bins of rapidity, integrated over $2<p_{T}<8\,\mathrm{GeV}$.
\end{itemize}
LHCb reconstructs the charmed hadrons in the decays $D^{0}\to K^{-}\pi^{+}$, $D^{+}\to K^{-}\pi^{+}\pi^{+}$, $D_{s}^{+}\to K^{-}K^{+}\pi^{+}$, where the kaon pair stems from a $\phi$ meson, and $\Lambda_{c}^{+}\to pK^{-}\pi^{+}$, and their charge conjugates. To obtain the production cross section, the measured yield is divided by the branching fraction of this decay. Just as we did for the fragmentation fractions (Sec.~\ref{subsec:hadron_structure}), we replace the branching fractions used in the measurements, and their uncertainties, by those of the PDG 2026~\cite{ParticleDataGroup:2026mpi}. The largest change is for the $\Lambda_{c}^{+}$ cross sections at 7$\,\mathrm{TeV}$, which were obtained with $\mathcal{B}(\Lambda_{c}^{+}\to pK^{-}\pi^{+})=(5.0\pm1.3)\%$. With the PDG 2026 value, $(6.37\pm0.21)\%$, these cross sections decrease by 22\%, and their uncertainty from the branching fraction decreases from 26\% to 3.3\%. All other cross sections change by less than 2\%.

Our calculation applies when the target is dense and the projectile is dilute, i.e.\ for $Y_F\geq Y_0$, or equivalently $x_{A}\le x_{0}$, and for $x_{p}\ge x_{0}$, with $x_{0}=0.01$. The first condition is imposed by the step function in Eq.~\eqref{eq:sigma_Q}. The second one is not, since the cross section is still well-defined for $x_{p}<x_{0}$, although the projectile can no longer be considered dilute. For the neutrino flux, this region is negligible (Sec.~\ref{subsec:pair}). 

In some of the LHCb bins, however, the regions $x_{A}>x_{0}$ or $x_{p}<x_{0}$ are important. Since our calculation is not reliable there, we exclude all bins in which one of the two provides more than 2\% of the cross section. To estimate the would-be contributions in the $x_{A}>x_{0}$ region, we freeze the dipole amplitude at its initial condition.
This leaves 526 bins for the fit to the LHCb data: 201 for $D^{0}+\bar{D}^{0}$ (97 in $pp$ and 104 in $p\mathrm{Pb}$ collisions), 157 for $D^{+}+D^{-}$ (100 and 57), 139 for $D_{s}^{+}+D_{s}^{-}$ (84 and 55), and 29 for $\Lambda_{c}^{+}+\bar{\Lambda}_{c}^{-}$ (2 and 27).

\subsection{Fit procedure\label{subsec:chi2}}

We determine the constants $K_{H}$ by minimising
\begin{equation}
\chi^{2}(\{K_{H}\})=\sum_{i,j}\big(d_{i}-K_{H_{i}}t_{i}\big)\big(C^{-1}\big)_{ij}\big(d_{j}-K_{H_{j}}t_{j}\big)\;,\qquad C=C^{\mathrm{exp}}+C^{\mathrm{th}}\;,\label{eq:chi2}
\end{equation}
where $d_{i}$ is the measured cross section in bin $i$, $t_{i}$ the cross section~\eqref{eq:sigma_D} calculated for that bin, and $H_{i}$ the hadron species of that bin. The covariance matrix $C$ is the sum of the experimental covariance $C^{\mathrm{exp}}$ and the theory covariance $C^{\mathrm{th}}$, since the experimental and the theoretical uncertainties are independent~\cite{AbdulKhalek:2019ihb}.

The experimental covariance contains the statistical and systematic uncertainties published by LHCb, with the following correlations:
\begin{itemize}
\item For the $pp$ data at 5.02 and 13$\,\mathrm{TeV}$, we use the correlation matrices published by LHCb, both between the bins for one hadron species and between $D^{0}$, $D^{+}$ and $D_{s}^{+}$.
\item For the $pp$ data at 7$\,\mathrm{TeV}$, LHCb states which sources of systematic uncertainty are correlated between the bins, and we treat these as fully correlated. The luminosity and the tracking are also fully correlated between the hadron species.
\item For the $p\mathrm{Pb}$ data, LHCb lists sources that are correlated between the bins, but gives no correlation matrix. We treat as fully correlated only the sources that have the same size in every bin, such as the luminosity and the branching fraction, and all others as uncorrelated. LHCb does not specify the correlations between the hadron species. We assume that the luminosity is fully correlated between species measured in the same data sample, and for $D^{+}$ and $D_{s}^{+}$ at 5.02$\,\mathrm{TeV}$ we assume the same also for the uncertainty from the detector material.
\item Between the $pp$ data sets at different energies, we use the correlations given by LHCb: 32\% for the luminosity at 5.02 and 13$\,\mathrm{TeV}$, and 30\% for the luminosity and 50\% for the tracking at 7 and 13$\,\mathrm{TeV}$. {For the luminosity at 5.02 and 7$\,\mathrm{TeV}$, LHCb does not provide any correlation value. We assume 30\%, similar to the other two pairs of energies. The fit hardly depends on this assumption: without correlation, or with full correlation, the constants $K_{H}$ change by less than 1\%.}
\item The branching fraction for a hadron species is fully correlated between all data sets for that species. We assume no other correlation between the two $p\mathrm{Pb}$ energies, or between the $p\mathrm{Pb}$ and the $pp$ data.
\end{itemize}

Some of these uncertainties, such as that of the luminosity, are multiplicative: they are a fixed percentage of the cross section. Taking this percentage of the \emph{measured} cross section would bias the fit towards a lower normalisation~\cite{DAgostini:1993arp}. In the fit, we therefore extract this percentage from the \emph{calculated} cross section $K_{H_{i}}t_{i}$, following Ref.~\cite{Ball:2009qv}. Since $C$ then depends on $K_{H}$, we iterate the minimisation until $K_{H}$ no longer changes. Once $K_{H}$ is determined in this way, we calculate the values of $\chi^{2}$ given below as usual, with the percentages of the \emph{measured} cross sections.

We construct the theory covariance from the variations of Sec.~\ref{subsec:parameters}, following Ref.~\cite{AbdulKhalek:2019ihb}. Each variation $v$ yields a new prediction $t^{v}_{i}$, which differs from the central one by the relative shift
\begin{equation}
\Delta^{v}_{i}=\frac{t^{v}_{i}}{t_{i}}-1
\end{equation}
in bin $i$. The covariance is the weighted sum of the products of these shifts:
\begin{equation}
C^{\mathrm{th}}_{ij}=K_{H_{i}}K_{H_{j}}t_{i}t_{j}\sum_{v}n_{v}\,\Delta^{v}_{i}\Delta^{v}_{j}\;.\label{eq:Cth}
\end{equation}
The weights $n_{v}$ are those of Ref.~\cite{AbdulKhalek:2019ihb}: a group of $m$ variations of $s$ independent quantities has $n_{v}=s/m$. The charm mass, varied up and down, has $s=1$ and $m=2$, hence $n_{v}=1/2$. 
The same holds for the rapidity factorisation scale $Y_F$, the parameter $C^2$, the parameters of the TMD PDF, and the two eigenvectors of each FF.
The seven-point prescription has six variations of two independent quantities, $\mu_{R}$ and $\mu_{F}$, hence $n_{v}=2/6=1/3$. The PDF uncertainty is calculated from the 29 pairs of eigenvectors within the CT18NLO PDF set with the Hessian prescription. Since the three-flavour CT18NLO PDF set has no eigenvectors to compute uncertainties, to still get an approximate estimate of PDF uncertainty, we multiply its gluon PDF by the ratio of each CT18NLO eigenvector to the central CT18NLO PDF as available in the Variable Flavour Number Scheme set (this is the main PDF set delivered by the CT collaboration and is accompanied by eigenvectors). These eigenvectors lead to an uncertainty band at 90\% confidence level (C.L.). We divide the resulting uncertainty by 1.645 to obtain the uncertainty at 68\% C.L. 

Each variation other than those of the FFs changes one quantity of the calculation, such as $\mu_{R}$ or the charm mass, in the same way for all hadron species and all data sets. In Eq.~\eqref{eq:Cth}, it is therefore fully correlated between the species and between the data sets. A variation of the FF of one species only shifts the bins of that species.

A variation that only rescales the prediction for a hadron species by a constant does not affect the quality of the fit, since the constant is absorbed by $K_{H}$. We therefore remove such overall factors from $\Delta^{v}_{i}$: for each hadron species, we first multiply the varied cross sections $t^{v}_{i}$ by a constant, such that their sum over all bins of this species in the fit is the same as for the central cross sections $t_{i}$. $C^{\mathrm{th}}$ then only contains the uncertainty of the shape, i.e.\ of the dependence of the cross section on $p_{T}$, the rapidity, the energy and the target.

\subsection{Fit results\label{subsec:results}}
The fitted normalisations are given in Table~\ref{tab:fit}. The joint fit considering the four hadron species to all the $pp$ and $p\mathrm{Pb}$ considered data leads to $\chi^{2}/\mathrm{ndf}=709/522=1.36$. When the two systems $pp$ and $pPb$ are fitted separately, it turns out that the $p\mathrm{Pb}$ data are described better than the $pp$ data, with $\chi^{2}/\mathrm{ndf}=1.13$ and 1.96, respectively. The correlation coefficients between the constants amount to 0.5--0.7 between different mesons, and to $\sim$ 0.1 between the mesons and $\Lambda_{c}^{+}$. For the fits to a part of the data, instead of the full dataset, we use the corresponding rows and columns of the experimental covariance matrix, and calculate $C^{\mathrm{th}}$ for these bins only.
The values of $\chi^{2}$ of these partial fits cannot be added, or compared with that of the joint fit. The uncertainties of the calculation are correlated between the datasets.

For the mesons, the joint fit gives values of $K_{H}$ between 2.3 and 3.5, and for $\Lambda_{c}^{+}$ a value of 8.6.
Since we use fragmentation fractions from $e^{+}e^{-}$ annihilation, the large value
of the $K_H$ factor for $\Lambda_{c}^{+}$ reflects the enhanced production of charm baryons in hadronic collisions, which was observed by ALICE at mid rapidity~\cite{ALICE:2021dhb}.
Table~\ref{tab:fit} also gives the ratios of the total cross sections that follow from the fit, $\sigma_{H}/\sigma_{D^{0}}=K_{H}f_{H}/(K_{D^{0}}f_{D^{0}})$.

As explained in Sec.~\ref{subsec:parameters}, we also refit the $K_H$ factors for each choice of $\mu_{R}$ and $\mu_{F}$. This gives values from 2.1 to 3.4
for $K_{D^{0}}$, i.e.\ from $-21\%$ to $+26\%$ with respect to the central fit. The other $K_H$ values change by similar relative amounts.

We emphasise that accounting for the theory covariance matrix is essential in the fit: with $C^{\mathrm{exp}}$ alone, $\chi^{2}/\mathrm{ndf}$ increases from 1.36 to 6.7, because the uncertainty of the shape of the calculation is typically larger than that of the data, which are very precise.

\begin{table}[t]
\centering
\small
\begin{tabular}{lccccc}
\hline
 & $D^{0}$ & $D^{+}$ & $D_{s}^{+}$ & $\Lambda_{c}^{+}$ & $\chi^{2}/\mathrm{ndf}$ \\
\hline
\multicolumn{6}{l}{\emph{Joint fit to all $pp$ and $p\mathrm{Pb}$ data}}\\
$K_{H}$ & $2.66\pm0.05$ & $2.26\pm0.05$ & $3.50\pm0.17$ & $8.63\pm0.62$ & 1.36 \\
$\sigma_{H}/\sigma_{D^{0}}$ & 1 & $0.396\pm0.008$ & $0.158\pm0.007$ & $0.361\pm0.026$ & \\
\hline
\multicolumn{6}{l}{\emph{Separate fit for each hadron species}}\\
$K_{H}$ & $2.72\pm0.07$ & $2.19\pm0.06$ & $3.58\pm0.23$ & $9.01\pm0.70$ & \\
$\chi^{2}/\mathrm{ndf}$ & 1.33 & 0.88 & 1.09 & 1.89 & \\
\hline
\multicolumn{6}{l}{\emph{Joint fits to the $pp$ and to the $p\mathrm{Pb}$ data}}\\
$K_{H}$, $pp$ & $2.87\pm0.08$ & $2.49\pm0.09$ & $4.15\pm0.23$ & -- & 1.96 \\
$K_{H}$, $p\mathrm{Pb}$ & $2.65\pm0.07$ & $2.21\pm0.06$ & $3.58\pm0.23$ & $8.18\pm0.63$ & 1.13 \\
$K_{p\mathrm{Pb}}/K_{pp}$ & $0.93\pm0.06$ & $0.89\pm0.05$ & $0.86\pm0.08$ & -- & \\
\hline
\multicolumn{6}{l}{\emph{Joint fits in ranges of $p_{T}$}}\\
$K_{H}$, $p_{T}<3\,\mathrm{GeV}$ & $2.60\pm0.06$ & $2.21\pm0.06$ & $3.49\pm0.21$ & $7.79\pm0.91$ & 1.03 \\
$K_{H}$, $3<p_{T}<6\,\mathrm{GeV}$ & $2.83\pm0.06$ & $2.44\pm0.06$ & $3.81\pm0.19$ & $9.03\pm0.71$ & 1.19 \\
$K_{H}$, $p_{T}>6\,\mathrm{GeV}$ & $2.35\pm0.05$ & $2.11\pm0.05$ & $3.02\pm0.17$ & $5.46\pm0.46$ & 1.04 \\
\hline
\end{tabular}
\caption{Fitted $K_{H}$ values, and the ratios of the total cross sections that follow from the joint fit. The quoted uncertainties of the $K_{H}$ values follow from the fit with the full covariance matrix $C$. They include the uncertainty of the shape of the calculation, but not that of its normalisation. The uncertainty of $K_{p\mathrm{Pb}}/K_{pp}$ combines in quadrature the fit uncertainties and the change of this ratio under the variations of the calculation. For $\Lambda_{c}^{+}$, we give no separate value for the $pp$ data, which consist of two bins only. The fits in ranges of $p_{T}$ do not include these two bins, which are integrated over $2<p_{T}<8\,\mathrm{GeV}$.\label{tab:fit}}
\end{table}

\subsection{Comparison with the data\label{subsec:tensions}}
In the joint fit, we use the same $K_{H}$ for $pp$ and $p\mathrm{Pb}$ collisions. Since no parameter of the initial condition for the nucleus is fitted to nuclear data, we can test this initial condition by fitting the $pp$ and the $pPb$ systems separately. For charmed meson production, the values of $K_{H}$ needed to accommodate the $p\mathrm{Pb}$ data are 7 to 14\% smaller than those for the $pp$ data (Table~\ref{tab:fit}). When each species is fitted on its own, they are smaller by 3\% for $D^{0}$, 13\% for $D^{+}$ and 10\% for $D_{s}^{+}$ with respect to the $pp$ case. 
Thus, when applying the $K$ normalisation factors extracted from $pp$ data to $p\mathrm{Pb}$ predictions, the latter lie above the $p\mathrm{Pb}$ data: our calculation underestimates the nuclear suppression. In Sec.~\ref{subsec:satdata}, we show this directly by comparing the ratio of the $p\mathrm{Pb}$ and $pp$ cross sections, in which $K_{H}$ cancels, with the LHCb data.
A stronger nuclear suppression brings the $K_H$ factors for the $pp$ and $p\mathrm{Pb}$ systems closer together, but does not improve the joint fit: with a nucleus that is thicker by a factor of 1.3, while keeping fixed its number of nucleons, the $K$ factors agree within 5\% for the mesons, while $\chi^{2}/\mathrm{ndf}$ increases from 1.36 to 1.41.

For the neutrino flux, we need the normalisation at all energies and rapidities, and assume that $K_{H}$ is constant. Within the range of the LHCb data, this is a good approximation: when we fit the $D^{0}$ data separately at each centre-of-mass energy, or in rapidity intervals of 0.5, $K_{D^{0}}$ stays always between 2.5 and 2.9, without a systematic trend. The only exception is the interval $1.5<y^{*}<2$ in $p\mathrm{Pb}$ collisions, with $K_{D^{0}}=1.9$. 

\begin{figure}[t]
\centering
\includegraphics[width=\textwidth]{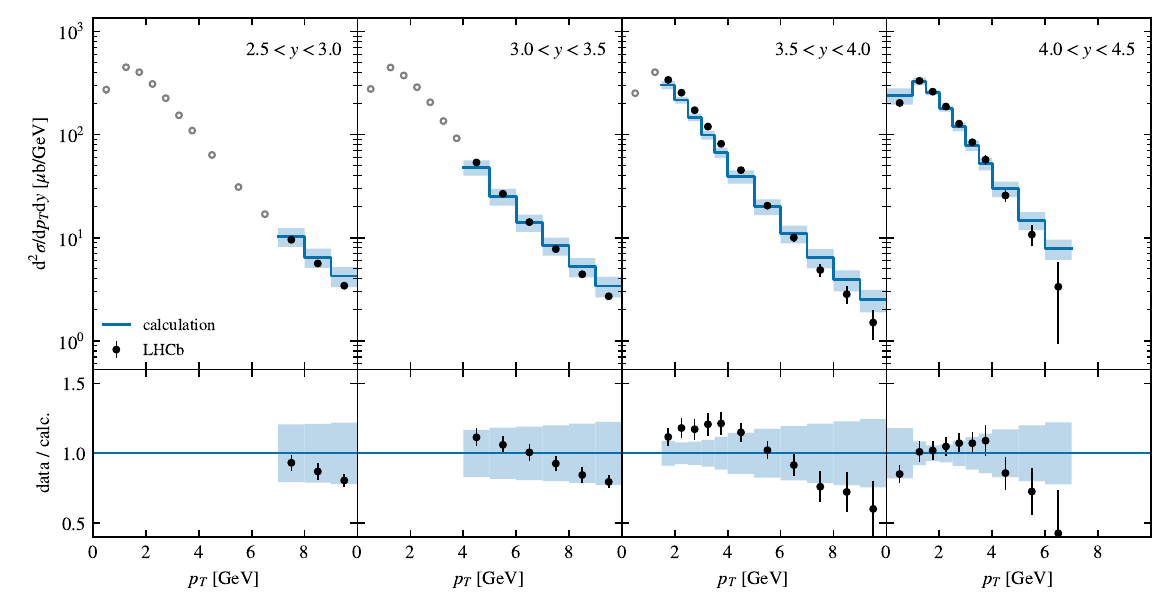}
\caption{$p_{T}$ distribution for $D^{0}+\bar{D}^{0}$ production in $pp$ collisions at $\sqrt{s}=13\,\mathrm{TeV}$~\cite{LHCb:2015swx} in different rapidity bins, compared with predictions from our calculation multiplied by the factor $K_{D^{0}}=2.66$. The error bars are the total experimental uncertainties. The band is the uncertainty of the shape of the calculation in each bin, i.e.\ the square root of the diagonal elements of $C^{\mathrm{th}}$. Open points lie outside the domain of validity of the CGC calculation (Sec.~\ref{subsec:data}) and are not fitted. Lower panels: ratio of data to theory.}\label{fig:pp13}
\end{figure}

\begin{figure}[t]
\centering
\includegraphics[width=\textwidth]{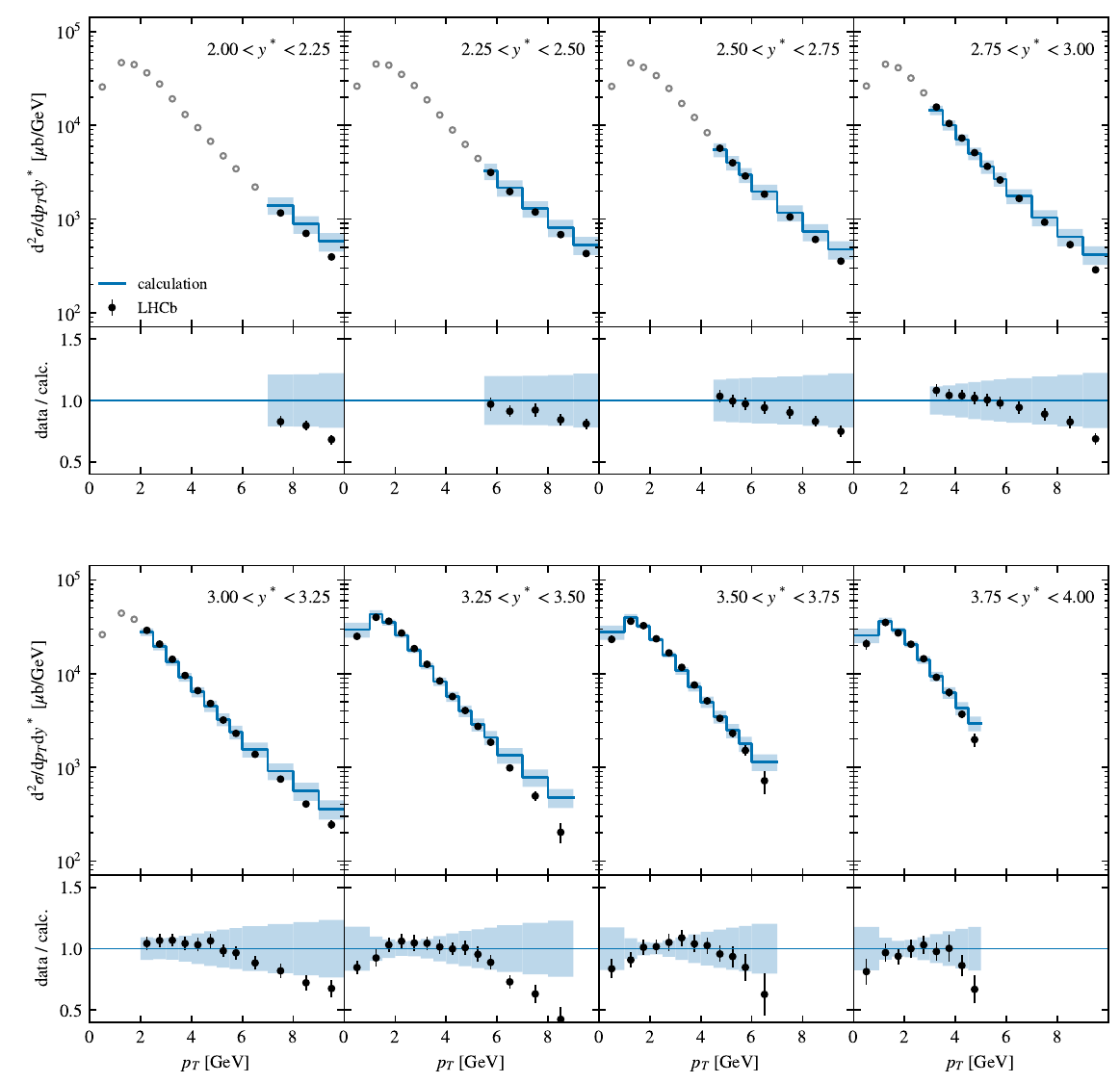}
\caption{Same as in Fig.~\ref{fig:pp13}, but for $p\mathrm{Pb}$ collisions at $\sqrt{s_{NN}}=8.16\,\mathrm{TeV}$~\cite{LHCb:pPb8}, in bins of the rapidity in the nucleon-nucleon centre-of-mass frame $y^{*}$. The interval $1.75<y^{*}<2$, which contains a single fitted bin, is not shown.}\label{fig:pPb8}
\end{figure}

Figs.~\ref{fig:pp13} and~\ref{fig:pPb8} compare the joint fit with the $D^{0}$ data at the highest $pp$ and $p\mathrm{Pb}$ energies. Up to $p_{T}\approx6\,\mathrm{GeV}$, the calculation agrees with the data within about 30\%. At larger $p_{T}$, the calculated spectra are too hard, in particular at large rapidities, where the ratio of the data to the calculation falls to 0.4--0.7 in the highest $p_{T}$ bins. 

As a consequence, the values of $K_{H}$ fitted in limited ranges of $p_{T}$ are lowest in the tails ($p_T > 6\,\mathrm{GeV}$, Table~\ref{tab:fit}). 
This behaviour is expected, since the effects of collinear gluon radiation from (anti-)charm quarks with $p_{T}\gg m_{Q}$, which soften the spectra, are missing in our calculation. For the neutrino flux, which depends on the cross section integrated over $p_{T}$, it hardly matters: only 1 to 3\% of the single-inclusive $D^{0}$ production cross section measured by LHCb comes from $p_{T}>6\,\mathrm{GeV}$.

The LHCb data are compatible with the FFs obtained from the Belle data, but constrain the FFs only weakly. When we fit the $\alpha_{H}$ and $\beta_{H}$ parameters to the LHCb data instead of the Belle data, together with $K_{H}$, the description hardly improves: for $D^{0}$, $\chi^{2}$ decreases by one unit, with two additional parameters. The mean momentum fraction $\langle\xi\rangle$ is then only determined to lie between 0.66 and 0.81 (at $\Delta\chi^{2}=4$), whereas the Belle data give $\langle\xi\rangle=0.692\pm0.003$. The LHCb data do show, however, that the fragmentation cannot be neglected in our calculation. If the $D^{0}$ meson carried the full momentum of the charm quark, i.e.\ for $\xi=1$, $\chi^{2}/\mathrm{ndf}$ of the fit to the $D^{0}$ data would increase from 1.33 to 1.91. A single normalisation would then no longer describe the $p_{T}$ spectra: separate fits below $3\,\mathrm{GeV}$ and above $6\,\mathrm{GeV}$ would give $K_{D^{0}}=3.0$ and 1.0, respectively, compared with the values $K_{D^{0}}=2.6$ and 2.4 that we get when including the FF.

\subsection{Saturation and the LHCb data\label{subsec:satdata}}

Gluon saturation  enters our calculation in different ways. First, through the initial conditions~\eqref{eq:MVe} and~\eqref{eq:Glauber}, which take multiple scatterings off the target into account. Second, in the evolution towards smaller $x_{A}$, the nonlinear term of the BK equation slows down the growth of the gluon density. Finally, the cross section~\eqref{eq:LOQQbar} itself contains products of two amplitudes $N$, which also describe multiple scattering.

The initial condition for the target proton is fixed by the HERA data. Using the LHCb data for $pp$ collisions, we can test whether the nonlinear terms in the evolution and in the cross section are needed. For this purpose, we repeat the fit with a linear calculation, in which we drop the nonlinear term of the BK equation and the products of two amplitudes, but keep the initial condition and the running coupling. Without the nonlinear term, the evolution is sensitive to large dipoles, for which the coupling~\eqref{eq:dipole_coupling} is strong. We therefore exclude dipoles larger than a size $r_{\mathrm{max}}$ from the evolution, and vary $r_{\mathrm{max}}$ between 2 and $5\,\mathrm{GeV}^{-1}$ (0.4 to $1\,\mathrm{fm}$). Most of the difference between the two calculations is absorbed by the normalisation, with $K_{D^{0}}$ between 2.3 and 4.2, instead of 2.9. The increase of the cross section with energy does not distinguish between them either: the ratios of the $D^{0}$ cross sections at $13\,\mathrm{TeV}$ to those at 5.02 and $7\,\mathrm{TeV}$~\cite{LHCb:2016ikn,LHCb:2015swx}, in which the normalisation cancels, are described equally well by both. The shape of the $p_{T}$ spectra, however, is described 
slightly 
better by the calculation with non-linear evolution than in the linear case. This is the main reason why $\chi^{2}/\mathrm{ndf}$ of the fit to the $pp$ data increases from 1.96 to 2.11, 2.18 and 2.34 for $r_{\mathrm{max}}=2$, 3 and $5\,\mathrm{GeV}^{-1}$.

The comparison of the predictions of our calculations with the $pp$ data  does not provide clear evidence for nonlinear evolution. The fact that the calculation with non-linear evolution describes the $p_{T}$ spectra slightly better than linear evolution is not conclusive, since, even in case of linear evolution, the initial condition~\eqref{eq:MVe} was fitted to the HERA data with nonlinear evolution. 
One can also remark that in previous PDF fits of LHCb data (e.g. the PROSA PDF fits~\cite{Zenaiev:2019ktw}) the gluon distribution turns out to rise monotonically for decreasing longitudinal momentum fractions in the low $x$ region probed by HERA and LHCb charm-production data, which, again, does not allow to clearly isolate any evidence for the onset of nonlinear effects and saturation at the LHC energies. Since our calculation is only at leading order, with a fitted normalisation, a conclusive test would require at least a calculation at next-to-leading order in the dilute-dense CGC. For the linear case, the initial condition of the dipole amplitude would also have to be fitted again to the HERA data, with linear evolution and without multiple scattering.

The proton-lead cross section would be $A$ times the proton-proton one if the projectile scattered off each nucleon independently. However, saturation is expected to be enhanced in large nuclei: the saturation scale grows with the thickness of the nucleus, approximately as $Q^{2}_{s}\propto A^{1/3}$.
In our calculation, the saturation effect follows from the initial condition~\eqref{eq:Glauber}, without any parameter that is adjusted to nuclear data. 
The LHCb data confirm that such a suppression is needed. Without it, the $K_{H}$ normalisation values for the mesons would be 32 to 37\% smaller for $p\mathrm{Pb}$ than for $pp$ collisions, and $\chi^{2}/\mathrm{ndf}$ of the joint fit would be 1.68. With saturation effects as included in our calculation, the difference of $K_H$ in $pp$ and $pPb$ collisions is reduced to 7 to 14\% (Table~\ref{tab:fit}), and the $\chi^{2}/\mathrm{ndf}$ of the joint fit is reduced to 1.36. The measured suppression is thus stronger than the calculated one. This can be seen directly in the nuclear modification factor $R_{p\mathrm{Pb}}$, the ratio of the $p\mathrm{Pb}$ cross section to $A$ times the $pp$ one, which LHCb measured for $D^{0}$ mesons at $2.5<y^{*}<4$~\cite{LHCb:2017yua,LHCb:pPb8}.\footnote{At $5.02\,\mathrm{TeV}$, the range is $2.5<y^{*}<3.5$ for $p_{T}>6\,\mathrm{GeV}$.} Our calculation gives a similar increase of $R_{p\mathrm{Pb}}$ with $p_{T}$ as the experimental data indicate, but lies above the data by 12 to 22\% at $8.16\,\mathrm{TeV}$, and by 1 to 16\% at $5.02\,\mathrm{TeV}$, depending on $p_{T}$. The $p\mathrm{Pb}$ data show a suppression
but do not prove that saturation is its cause. Nuclear PDFs fitted to a part of these data also describe the suppression~\cite{Eskola:2021nhw,AbdulKhalek:2022fyi}, and coherent energy loss in the nucleus can explain about half of it~\cite{Arleo:2021bpv}.

\section{Energy spectra of charmed hadrons\label{sec:xE}}
To calculate the neutrino flux, we need the energy spectrum of the charmed hadrons in the rest frame of the target~\cite{Lipari:1993hd,Gondolo:1995fq}. We express it in terms of $x_{E}=E_{H}/E_{p}$, the ratio of the energies of the hadron and the projectile. At high energies, it is given by:
\begin{equation}
\frac{\mathrm{d}\sigma_{H}}{\mathrm{d}x_{E}}(x_{E},E_{p})=\int\mathrm{d}y_{H}\,\mathrm{d}^{2}\mathbf{p}_{H}\,\frac{\mathrm{d}\sigma_{H}}{\mathrm{d}y_{H}\mathrm{d}^{2}\mathbf{p}_{H}}\,\delta\Big(x_{E}-\frac{p^{+}_{H}}{p^{+}_{p}}\Big)\;,\qquad x_{E}=\xi x_{Q}\;,\label{eq:dsigma_dxE}
\end{equation}
where $x_{Q}=zx_{p}$ is the momentum fraction of the heavy quark before fragmentation, and $E_p$ is related to the square of the centre-of-mass energy $s$ in the double-differential cross section~\eqref{eq:sigma_D} through $s\simeq2m_{N}E_{p}$, with $m_{N}$ the nucleon mass. The cross section~\eqref{eq:sigma_D} is multiplied by the constant $K_{H}$ of the joint fit. All spectra in this section are for one charge state, i.e.\ for half of the sum of $H$ and $\bar{H}$ to which $K_{H}$ is fitted.

In Eq.~\eqref{eq:dsigma_dxE}, we integrate over the transverse momentum of the hadron, and thereby also over that of the projectile gluon. The TMD PDF of the projectile then reduces to the collinear gluon PDF to which it is normalised, Eq.~\eqref{eq:norm_TMDPDF}, which we use for the $x_{E}$ spectra.\footnote{This is exact if the scale $\mu$ does not depend on the transverse momentum of the projectile gluon. We therefore take $\mu^{2}=m^{2}_{Q}+\mathbf{p}^{2}_{1}$ instead of Eq.~\eqref{eq:scales}. We have checked the effect for $pp$ collisions at projectile energies $E_p = 10^5$ and $10^8$ GeV,
and found that this approximation increases the prompt neutrino flux by 4 to 7\%.}
The constants $K_{H}$, on the other hand, are fitted to LHCb $p_{T}$ spectra. The $K_H$ values depend on the TMD PDF used in the fit. When we use the collinear PDF instead and fit $K_{D^{0}}$ again, the calculated cross section for $D^{0}+\bar{D}^{0}$ production exceeds the data by 40 to 65\% for $p_{T}<1\,\mathrm{GeV}$, compared with 20 to 35\% when using the TMD PDF. Over the full range of $p_{T}$, the difference is small: $\chi^{2}/\mathrm{ndf}$ of the fit to the $D^{0}$ data increases from 1.33 to 1.38, and $K_{D^{0}}$ by 4\%.

\subsection{Proton-air collisions\label{subsec:pair}}

We calculate the $x_{E}$ spectra in $p$-air collisions for projectile energies up to $3\times10^{10}\,\mathrm{GeV}$. Due to the step function in Eq.~\eqref{eq:sigma_Q}, contributions with $x_{A}>x_{0}$ are absent. When we estimate them in the same way as for the LHCb bins (as explained in Sec.~\ref{subsec:data}), it turns out that they amount to $\sim$ 10\% of the neutrino flux at $E_{\nu}=3\times10^{3}\,\mathrm{GeV}$, the lowest energy that we show in the plots of Sec.~\ref{sec:flux}, and to $\sim$ 2\% at $E_{\nu}=10^{4}\,\mathrm{GeV}$. Contributions with $x_{p}<x_{0}$, for which the projectile is not dilute, amount to about 1\% of the flux.

\begin{figure}[t]
\centering
\includegraphics[width=\textwidth]{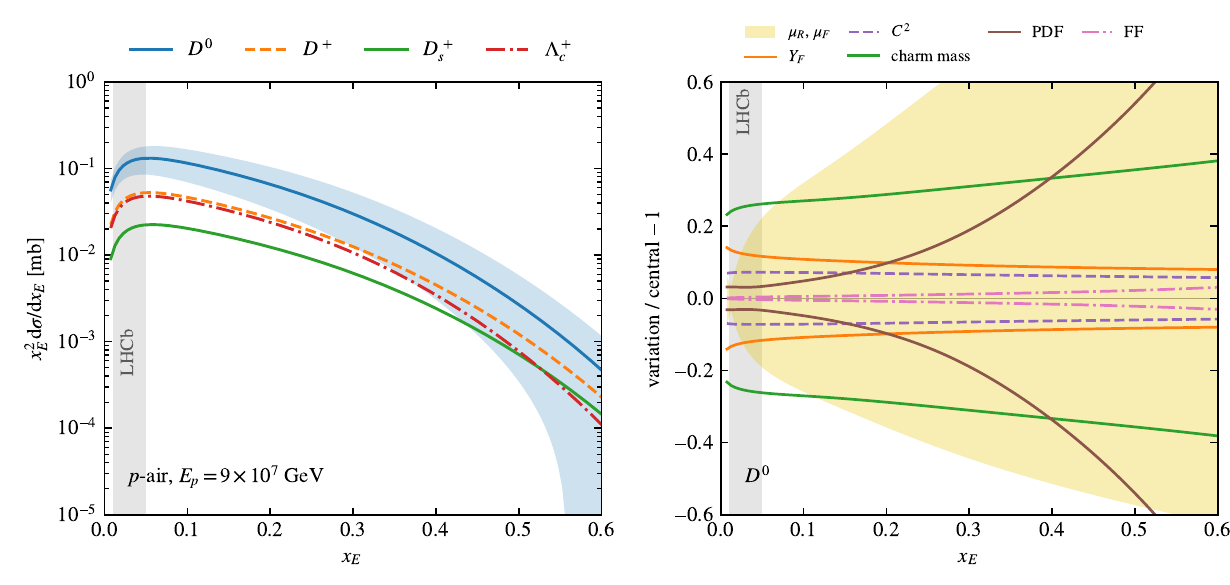}
\caption{Left: $x_{E}$ spectra of charmed hadrons in $p$-air collisions at a projectile energy of $9\times10^{7}\,\mathrm{GeV}$, weighted with $x_{E}^{2}$, computed according to our CGC approach. The band is the total uncertainty of the $D^{0}$ spectrum. Right: relative uncertainties of the $D^{0}$ spectrum. The band is the envelope of the seven-point variation of $\mu_{R}$ and $\mu_{F}$, where $K_{D^{0}}$ is refitted for each scale combination. The lines are the other uncertainties of Sec.~\ref{subsec:parameters}, for which $K_{D^{0}}$ is kept at its central value. The PDF uncertainty is given at 68\% confidence level, using the CT18NLO PDF set. The grey areas mark the range in $x_{E}$ covered by the LHCb data at $\sqrt{s}=13\,\mathrm{TeV}$.\label{fig:xEair}}
\end{figure}

The $x_E$ spectra are shown in Fig.~\ref{fig:xEair}.
In the computation of prompt neutrino fluxes, the $x_E$ spectra, before being integrated, are weighted with a factor depending on the cosmic-ray (CR) primary flux~\cite{Lipari:1993hd,Gondolo:1995fq}.
At high energies, the CR primary flux falls steeply with the energy, approximately as $E_{p}^{-\gamma}$, and, under the customary approximations, the weighting factor amounts to $x_E^{\gamma -1}$.
In the figure, we therefore multiply the spectra by $x_{E}^{2}$, the weight for $\gamma=3$, which is the slope of the broken power law spectrum of Refs.~\cite{Gondolo:1995fq,Enberg:2008te} above $5\times10^{6}\,\mathrm{GeV}$, not too different from the slope actually measured above the knee~\cite{ParticleDataGroup:2026mpi}.

Fig.~\ref{fig:xEair} illustrates the main difficulty in predicting the prompt neutrino fluxes: most of the relevant part of the spectrum lies outside the range of the LHCb data. The fitted data cover in fact $0.01\lesssim x_{E}\lesssim0.09$, and reach the upper end of this range only at $\sqrt{s}=5.02\,\mathrm{TeV}$. At $\sqrt{s}=13\,\mathrm{TeV}$, the energy used as input for the predictions in the figure, the region covered by LHCb data ends at $x_{E}\approx0.05$.
The area under the curves is a key quantity for the determination of the charmed hadron fluxes in the computation of prompt neutrino fluxes.
For $D^{0}$ mesons, 63\% of this area comes from $x_{E}>0.09$, and 82\% from $x_{E}>0.05$. The flux predictions therefore are sensitive to phase-space regions wider than those probed by the datasets released by LHCb and other collider experiments.

The right panel of the same figure shows how the uncertainties grow when moving to $x_E$ regions far from those probed by the LHCb data. The uncertainty from $\mu_{R}$ and $\mu_{F}$ is smallest at $x_{E}\approx0.01$, at the lower end of the region where the fitted data lie, because the normalisation is refitted for each
($\mu_R$, $\mu_F$) combination. It then grows quickly, to about 30\% at $x_{E}=0.1$.
Together with the charm mass, which mostly changes the normalisation, it dominates up to $x_{E}\approx0.4$. For larger $x_E$ values, the PDF uncertainty becomes equally important and then blows up, because very large $x_E$ corresponds to extreme longitudinal momentum fractions $x$, where data to constrain PDFs are scarce or absent.
The other uncertainties stay below 15\%.

\subsection{Nuclear modification and nonlinear effects\label{subsec:nucmod}}

In our calculation, the strong suppression in lead does not carry over to Air: per nucleon, the $D^{0}$ spectrum in $p$-Air collisions is only 1 to 6\% smaller than in $pp$ collisions, for all $x_{E}$ and for projectile energies between $10^{4}$ and $3\times10^{10}\,\mathrm{GeV}$. One reason is that the Air nuclei are light.
Another one is our treatment of the periphery: about 60\% of the nucleons lie at impact parameters where $\lambda(b)<1$, for which our calculation contains no nuclear modification (see Sec.~\ref{subsec:hadron_structure}).

\begin{table}[t]
\centering
\begin{tabular}{lcccc}
\hline
$E_{\nu}$ & $10^{4}\,\mathrm{GeV}$ & $10^{5}\,\mathrm{GeV}$ & $10^{6}\,\mathrm{GeV}$ & $10^{7}\,\mathrm{GeV}$\\
\hline
$r_{\mathrm{max}}=2\,\mathrm{GeV}^{-1}$ & 1.09 & 1.04 & 1.06 & 1.19\\
$r_{\mathrm{max}}=3\,\mathrm{GeV}^{-1}$ & 1.01 & 1.04 & 1.16 & 1.39\\
$r_{\mathrm{max}}=5\,\mathrm{GeV}^{-1}$ & 0.93 & 1.06 & 1.29 & 1.67\\
\hline
\end{tabular}
\caption{Prompt neutrino flux from the linear calculation, divided by the one from the nonlinear calculation, for three values of the largest dipole size $r_{\mathrm{max}}$ in the linear evolution. In both cases, the constants $K_{H}$ are fitted to the $pp$ data. The primary flux is H3a~\cite{Gaisser:2011klf}. Since only the ratio matters, we use the spectra for $pp$ collisions, and neglect the interactions of the $D$ mesons in the atmosphere.\label{tab:lin}}
\end{table}

Additionally, we consider the nonlinear terms in the evolution and in the cross section. Table~\ref{tab:lin} compares the flux from the linear calculation of Sec.~\ref{subsec:satdata} with ours. Up to $E_{\nu}=10^{6}\,\mathrm{GeV}$, the two differ by less than 30\%, depending on $r_{\mathrm{max}}$, which is less than the uncertainty of our calculation (Sec.~\ref{sec:flux}). The reason is that
the flux at $10^{6}\,\mathrm{GeV}$
is dominated by values of $x_{A}$ around $10^{-5}$, which the LHCb data probe, such that the fit of $K_{H}$ absorbs most of the difference. At $10^{7}\,\mathrm{GeV}$, the flux mostly comes from projectile energies above those of the LHCb data, and the linear calculation is up to 67\% larger. Once the normalisation is fitted to the LHCb data, the prompt flux below $E_{\nu}\approx10^{6}\,\mathrm{GeV}$ is thus not a sensitive probe of the nonlinear terms.

\subsection{Comparison with next-to-leading order, and the role of the hadronisation\label{subsec:prosa}\label{subsec:ffxE}}

\begin{figure}[t]
\centering
\includegraphics[width=\textwidth]{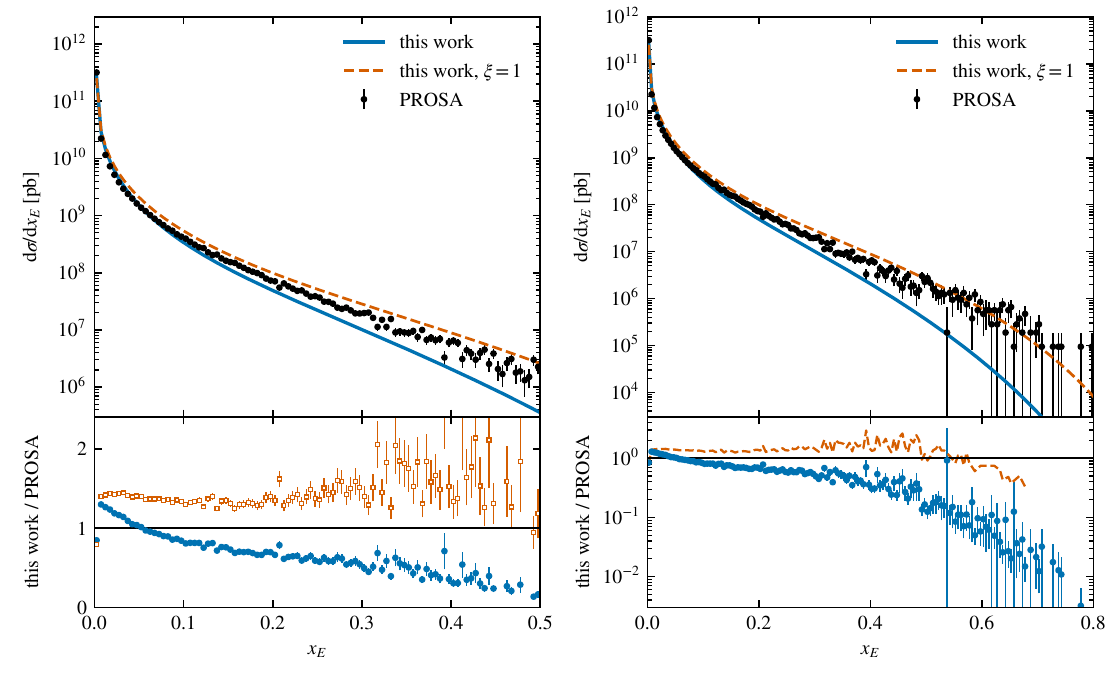}
\caption{Cross section for $D^{+}$ production in $pp$ collisions at a projectile energy of $10^{8}\,\mathrm{GeV}$ ($\sqrt{s}=13.7\,\mathrm{TeV}$) as a function of $x_{E}$, in bins of width 0.005, for $x_{E}<0.5$ (left) and for the full range (right). Points: calculation in the PROSA setup~\cite{Zenaiev:2019ktw}, with its statistical uncertainty. Solid line: our result. Dashed line: our result when the $D^{+}$ meson carries the full momentum of the charm quark ($\xi=1$), with the same $K_{D^{+}}$. Lower panels: ratio of our two results to the PROSA calculation, on a linear scale (left, with open squares for $\xi=1$) and on a logarithmic scale (right).\label{fig:prosa}}
\end{figure}

We compare our spectra with a calculation at next-to-leading order (NLO) in collinear factorisation. Fig.~\ref{fig:prosa} shows the $D^{+}$ spectrum in $pp$ collisions at $E_{p}=10^{8}\,\mathrm{GeV}$, together with a calculation in the PROSA setup~\cite{Zenaiev:2019ktw}, in which NLO matrix elements are matched~\cite{Nason:2004rx,Frixione:2007vw,Frixione:2007nw} to the parton shower and the hadronisation of \textsc{Pythia}~8~\cite{Sjostrand:2014zea}. Instead of the scale of Ref.~\cite{Zenaiev:2019ktw}, we use $\mu_{R}=\mu_{F}=H_{T}/2$ here, where $H_{T}$ is the sum of the transverse masses of the final-state partons.

For $x_{E}<0.05$, where 97\% of the $D^{+}$ mesons are produced, the two calculations agree within 30\%: on average, the ratio of our spectrum to the PROSA calculation is 0.85 for $x_{E}<0.005$, and 1.2 for $0.005<x_{E}<0.05$. At larger $x_{E}$, our spectrum falls much faster than that of PROSA. The ratio of the two spectra decreases to 0.6 for $0.2<x_{E}<0.3$, to 0.3 for $0.4<x_{E}<0.55$, and to 0.07 for $0.55<x_{E}<0.8$. This difference at large $x_{E}$ is important for the neutrino flux. Only about 1\% of the $D^{+}$ mesons have $x_{E}>0.1$, but for $\gamma=3$ (Sec.~\ref{subsec:pair}), these mesons contribute 60\% of the $D^{+}$ flux in our calculation, and 70\% in the PROSA calculation. As a result, our flux of $D^{+}$ mesons is about 30\% smaller than that of PROSA.

The two calculations differ in the partonic cross section, in the PDFs, and in the hadronisation. To find out whether the partonic cross section causes the difference at large $x_{E}$, we make a second comparison, for the charm quarks before hadronisation. The spectra are then a function of the momentum fraction $x_{Q}$ of the charm quark, which is related to that of the meson by $x_{E}=\xi x_{Q}$. Instead of the PROSA calculation, we use a simulation at NLO with \textsc{MadGraph5\_aMC@NLO}~\cite{Alwall:2014hca,Frixione:2002ik}, matched to the parton shower of \textsc{Pythia}~8.3~\cite{Bierlich:2022pfr,Skands:2014pea}, with $\mu_{R}=\mu_{F}=H_{T}/2$, the charm mass of our calculation and, for the matrix elements, the same PDF set. Since we are only interested in the shapes, we multiply the spectrum of the simulation by a constant, such that the integrals of the two spectra over $0.01<x_{Q}<0.09$, weighted with $x^{2}_{Q}$, are the same. At $E_{p}=10^{8}\,\mathrm{GeV}$, the two shapes then agree within 4\% for $0.01<x_{Q}<0.3$, and within 11\% for $0.3<x_{Q}<0.5$, which is the statistical precision of the simulation in this range. Only for $0.5<x_{Q}<0.7$ is our spectrum softer, with a ratio of $0.61\pm0.12$. At any value of $x_{E}$ below 0.35, however, more than 80\% of the $D^{+}$ mesons in our calculation stem from charm quarks with $x_{Q}<0.5$, where the shapes agree. The partonic cross section is therefore unlikely to explain why our $D^{+}$ spectrum already falls below that of PROSA for $0.1<x_{E}<0.35$. The remaining candidates are the PDFs, whose effect on the shape we have not determined, and the hadronisation, which we discuss below.

With the same simulation, we can also compare the dependence on the projectile energy, which is relevant because we fit the constants $K_{H}$ at LHC energies, but also use them at lower energies. For this purpose, we integrate the two charm-quark spectra with the weight $x^{2}_{Q}$, since the flux is approximately proportional to this integral for $\gamma=3$ (Sec.~\ref{subsec:pair}). When the two calculations are normalised to each other at $E_{p}=10^{8}\,\mathrm{GeV}$, our integral is 17 to 29\% larger than that of the simulation at $E_{p}=10^{5}$, $10^{6}$ and $10^{7}\,\mathrm{GeV}$. For our choice of the scales in the simulation, this difference is smaller than the uncertainty of our calculation (Sec.~\ref{sec:flux}). For the other scales of the seven-point prescription, calculated with the PDF set ABMP16~\cite{Alekhin:2018pai}, the difference lies between 10 and 60\%. Finally, the simulation contains the channels $q\bar{q}$ and $qg$, which are missing in our calculation. These channels contribute at most 11\% and 4\% to the integral in the simulation, calculated with ABMP16 as well.

In our calculation, the $D^{+}$ meson takes a fraction $\xi$ of the momentum of the charm quark, distributed according to the FF, which is fitted to $e^{+}e^{-}$ annihilation. In \textsc{Pythia}, on the other hand, the charm quark can be connected to the remnant of the projectile by a colour string, which can pull the meson towards larger momenta~\cite{Norrbin:2000zc}. To estimate how much this could matter, we repeat our calculation for the extreme case in which every $D^{+}$ meson carries the full momentum of the charm quark ($\xi=1$), with the same constant $K_{D^{+}}$. The ratio of our spectrum to the PROSA calculation is then 0.8 for $x_{E}<0.005$, between 1.3 and 1.6 for $0.005<x_{E}<0.55$, and $0.9\pm0.1$ for $0.55<x_{E}<0.8$. With the FF, in contrast, this ratio decreases from 1.2 to 0.07 between $x_{E}=0.005$ and 0.8. The shape of the PROSA spectrum at large $x_{E}$ is thus much closer to our result for $\xi=1$ than to our result with the FF. For $\gamma=3$, our flux of $D^{+}$ mesons is 1.4 times that of PROSA for $\xi=1$, and 0.7 times with the FF, such that the PROSA calculation lies between our two results.

The hadronisation at large $x_{E}$ is thus a source of uncertainty for the neutrino flux, which is not included in the uncertainty given in Sec.~\ref{sec:flux}. The FFs are determined in $e^{+}e^{-}$ annihilation, but in hadronic collisions, the remnant of the projectile can also play a role: a charm quark with large $x_{Q}$ is close in rapidity to this remnant, and can for instance recombine with one of its valence quarks~\cite{Braaten:2002yt}. Fixed-target experiments with hadron beams indeed observe different yields of charmed hadrons and their antiparticles at large $x_{F}$~\cite{SELEX:2001iqh,E791:1996htn}. We cannot calculate this effect, but we can estimate how large the consequences for the flux could be. If the difference with the PROSA calculation in Fig.~\ref{fig:prosa} were entirely due to the hadronisation, the flux of $D^{+}$ mesons for $\gamma=3$ would be larger than ours by a factor of 1.4. In the extreme case $\xi=1$ for all charmed hadrons, the neutrino flux would be larger by a factor of 1.6 to 2.2 for $3\times10^{3}<E_{\nu}<10^{8}\,\mathrm{GeV}$, depending on the energy and on the spectrum of the primary cosmic rays.

\section{Comparison of our approach with earlier small-$x$ calculations\label{sec:earlier}}

The prompt flux was calculated earlier in the dipole picture of heavy-quark production~\cite{Nikolaev:1994de,Kopeliovich:2002yv} by Enberg, Reno and Sarcevic~\cite{Enberg:2008te} (ERS), and by Bhattacharya et al.~\cite{Bhattacharya:2016jce} (BEJKRSS). ERS use the dipole cross section of Ref.~\cite{Soyez:2007kg}, a parametrisation inspired by approximate solutions of the BK equation, in which the dependence on $x_{A}$ is parametrised as well, with a saturation scale that grows as a fitted power of $1/x_{A}$. BEJKRSS add two others. The first is derived from a parametrisation of the structure function $F_{2}$~\cite{Block:2014kza}. The second is a numerical solution of the BK equation with running coupling~\cite{Albacete:2010sy}. Its initial condition and the scale of the running coupling are fitted to data, but the dependence on $x_{A}$ follows from the evolution. This is the more rigorous approach, and the one that we follow, with a more recent fit~\cite{Lappi:2013zma}.

\subsection{Approximation of the kinematics\label{subsec:dipole_kin}}
ERS and BEJKRSS describe the same physical process as we do, but start from a cross section that is already integrated over the momenta of the quark and the antiquark, at a fixed value of $x_{A}$~\cite{Nikolaev:1994de}. However, $x_{A}$ itself depends on these momenta, and so do $x_{p}$, the scales, and the momentum fraction $x_{Q}$ of the heavy quark. In our calculation, all these quantities are evaluated for each value of the momenta, before we integrate over them. In the calculations of ERS and BEJKRSS, they have to be approximated. Besides the choice of the inputs, this is the main difference between their calculations and ours. For $x_{p}$ and $x_{A}$, they take the values corresponding to a heavy-quark pair with invariant mass $M$, rapidity $y$ and no transverse momentum, such that the cross section becomes:
\begin{equation}
\frac{\mathrm{d}\sigma_{Q\bar{Q}}}{\mathrm{d}y}=x_{p}\,g(x_{p};\mu^{2}_{F})\,\langle\hat{\sigma}_{Q\bar{Q}}\rangle_{Y_F}\;,\qquad x_{p}=\frac{M}{\sqrt{s}}\,e^{y}\;,\qquad x_{A}=\frac{M}{\sqrt{s}}\,e^{-y}\;,\label{eq:x_threshold}
\end{equation}
where $\langle\hat{\sigma}_{Q\bar{Q}}\rangle_{Y_F}$ is the integrated cross section of Ref.~\cite{Nikolaev:1994de} for a gluon to split into a heavy quark-antiquark pair and to scatter off the target, evaluated at $Y_F=\ln(x_{0}/x_{A})$ in our notation. In the following, we refer to Eq.~\eqref{eq:x_threshold} as the ``dipole formulas''. For the rapidity distribution, BEJKRSS place the pair at threshold, $M=2m_{Q}$ (Eq.~(2.6) of Ref.~\cite{Bhattacharya:2016jce}). ERS do not specify $M$, and we use the same value with their inputs.\footnote{With this value, we reproduce the shape of the standard charm-quark spectrum in Fig.~3 of Ref.~\cite{Enberg:2008te} within 2\%, with a normalisation that is 13\% larger. With $M=4\,\mathrm{GeV}$, the normalisation agrees within 2\%, and the ratio for the inputs of ERS in Fig.~\ref{fig:chain} would be 1.2 to 1.4 instead of 0.9 to 1.0.} The momentum of the individual heavy quark is replaced by that of the pair, i.e.\ $x_{Q}\simeq x_{p}$ instead of $x_{Q}=zx_{p}$. The coupling is fixed to $\alpha_{s}=0.373$ by BEJKRSS, who state that ERS did the same~\cite{Bhattacharya:2016jce}, and both take $\mu_{F}=2m_{Q}$ as the central value.

In our calculation, the cross section~\eqref{eq:LOQQbar} is differential in the momenta of the quark and the antiquark. In terms of their rapidities $y_{1}$, $y_{2}$ and transverse masses $m_{T1}$, $m_{T2}$, the momentum fractions are:
\begin{equation}
x_{p}=\frac{m_{T1}\,e^{y_{1}}+m_{T2}\,e^{y_{2}}}{\sqrt{s}}\;,\qquad x_{A}=\frac{m_{T1}\,e^{-y_{1}}+m_{T2}\,e^{-y_{2}}}{\sqrt{s}}\;,\label{eq:x_ours}
\end{equation}
where the second expression is our estimate~\eqref{eq:xA_LO} of $x_{A}$. The value of $Y_F=\ln(x_{0}/x_{A})$ at which the target average is evaluated in Eq.~\eqref{eq:sigma_Q} thus changes with the momenta over which we integrate. The momentum fractions in Eq.~\eqref{eq:x_threshold} follow from Eq.~\eqref{eq:x_ours} for vanishing transverse momenta and $y_{1}=y_{2}=y$ with $M=2m_{Q}$. For the same $x_{p}$, this gives the smallest value of $x_{A}$ that is kinematically possible, which increases the cross section. Similarly, the central value of our scales is the transverse mass of the charm quark, Eq.~\eqref{eq:scales}, instead of a constant. 

Independently of the kinematics, the partonic cross section $\langle\hat{\sigma}_{Q\bar{Q}}\rangle_{Y_F}$ in Eq.~\eqref{eq:x_threshold} differs slightly from ours. This can be seen by taking the target average of our partonic cross section, Eq.~\eqref{eq:LOQQbar}, keeping $Y_F$ fixed, and integrating over the momenta. Compared with the result, the cross section of Ref.~\cite{Nikolaev:1994de} contains a negative term that is suppressed by $1/N^{2}_{c}$, which we neglect in the large-$N_{c}$ limit, while lacking a term with a product of two dipole amplitudes, which is of higher order in the exchange of gluons with the target. For the same $Y_F$ and the same inputs, the partonic cross section of Ref.~\cite{Nikolaev:1994de} is 8 to 16\% smaller than ours for $10^{-7}<x_{A}<x_{0}$.

\subsection{Effect on the charm cross section\label{subsec:dipole_norm}}
Neither ERS nor BEJKRSS multiply the dipole formulas by a normalisation factor, whereas our calculation requires $K_{D^{0}}=2.66$ (Sec.~\ref{subsec:results}). BEJKRSS find that their rapidity distributions of $D^{0}$ mesons agree with the LHCb data at 7 and 13$\,\mathrm{TeV}$, and point out that this is only possible because of the wide range of factorisation scales, from $m_{Q}$ to $4m_{Q}$ (Sec.~2.4 of Ref.~\cite{Bhattacharya:2016jce}).

\begin{figure}[t]
\centering
\includegraphics[width=\textwidth]{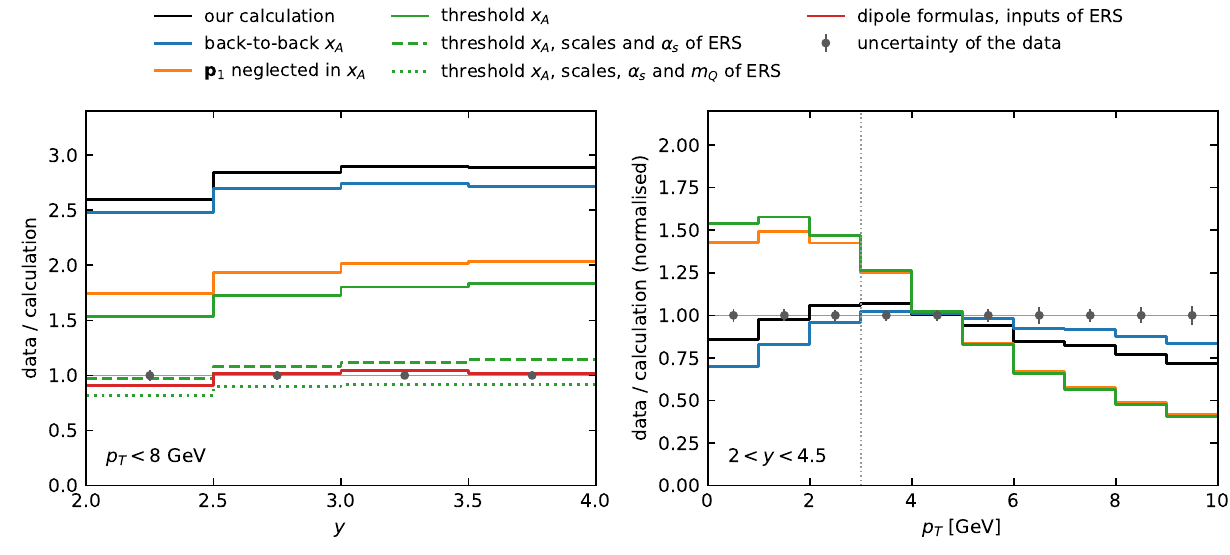}
\caption{Cross section for $D^{0}+\bar{D}^{0}$ production in $pp$ collisions at $\sqrt{s}=13\,\mathrm{TeV}$: LHCb data~\cite{LHCb:2015swx} divided by the calculation. A ratio larger than one means that the calculation lies below the data. Left: without normalisation factor, as a function of rapidity for $p_{T}<8\,\mathrm{GeV}$, including the bins outside the kinematic domain of our calculation (Sec.~\ref{subsec:data}). Black: our calculation. Blue, orange and solid green: our calculation with increasingly simple approximations of $x_{A}$, namely the back-to-back value (Sec.~\ref{subsec:parameters}), the one in which $\mathbf{p}_{1}$ is neglected, and the threshold value $x_{A}=4m^{2}_{Q}/(x_{p}s)$. Dashed green: our calculation with this threshold value, constant scales $\mu_{R}=\mu_{F}=2m_{Q}$ and the coupling $\alpha_{s}=0.373$ of ERS. Dotted green: the same with their charm mass, $m_{Q}=1.3\,\mathrm{GeV}$. Red: the dipole formulas with all inputs of ERS. Right: as a function of the transverse momentum of the meson, summed over $2<y<4.5$, with each calculation normalised to the data for $3<p_{T}<10\,\mathrm{GeV}$, for our calculation with the four choices of $x_{A}$. The dotted line marks $p_{T}=3\,\mathrm{GeV}$. The points show the experimental uncertainties.\label{fig:chain}}
\end{figure}

To understand why our calculation requires such a factor and theirs do not, we go from our calculation to that of ERS step by step. The left panel of Fig.~\ref{fig:chain} shows the ratio of the LHCb data at $\sqrt{s}=13\,\mathrm{TeV}$ to the calculation, without normalisation factor, for these steps. For our full calculation, this ratio is 2.6 to 2.9, depending on the rapidity, consistent with the fitted values of $K_{D^{0}}$ in Sec.~\ref{subsec:tensions}. We first introduce the approximations and inputs of ERS one by one in our own calculation. With the back-to-back value of $x_{A}$ (Sec.~\ref{subsec:parameters}), the ratio hardly changes. It decreases to between 1.7 and 2.0 when we also neglect the transverse momentum $\mathbf{p}_{1}$ of the heavy quark in $x_{A}$, i.e.\ with $x_{A}=m^{2}_{Q}/(z\bar{z}x_{p}s)$, and to between 1.5 and 1.8 with the threshold value $x_{A}=4m^{2}_{Q}/(x_{p}s)$, which in addition sets $z=1/2$ in $x_{A}$. The momentum fraction $x_{p}$ is not approximated in these steps. Constant scales $\mu_{R}=\mu_{F}=2m_{Q}$ hardly change the ratio further (not shown separately). The largest single step is the coupling of ERS, $\alpha_{s}=0.373$ instead of $\alpha_{s}(4m^{2}_{Q})=0.24$, which brings the ratio to between 1.0 and 1.1. With their charm mass, $m_{Q}=1.3\,\mathrm{GeV}$ instead of $1.5\,\mathrm{GeV}$, it is between 0.8 and 0.9. Finally, we replace our calculation by the dipole formulas~\eqref{eq:x_threshold} with $M=2m_{Q}$, and with the dipole cross section and the leading-order gluon PDF~\cite{Martin:2002dr} of ERS. We multiply them by $2f_{D^{0}}$ to obtain the cross section for $D^{0}+\bar{D}^{0}$ mesons with the rapidity of the pair. The ratio is then between 0.9 and 1.0. The size of the individual steps depends on their order. With the threshold value of $x_{A}$ and the coupling of ERS, our own calculation would thus not need a normalisation factor either. A calculation at leading order is expected to need such a factor, and the normalisation alone does not tell us whether these approximations are justified.

Within our calculation, the value of $x_{A}$ in Eq.~\eqref{eq:x_threshold} with $M=2m_{Q}$ can be tested with the measured $p_{T}$ spectra (right panel of Fig.~\ref{fig:chain}). It corresponds to $x_{A}=4m^{2}_{Q}/(x_{p}s)$ and, unlike our Eq.~\eqref{eq:x_ours}, does not increase with the transverse momenta, which makes the calculated spectra too hard. To quantify this, we compare our calculation, once with Eq.~\eqref{eq:x_ours} and once with this threshold value, with the $D^{0}$ data in $pp$ collisions at the three energies of our fit, with a free normalisation in each range of $p_{T}$ and the full covariance (Sec.~\ref{subsec:chi2}). For $p_{T}>3\,\mathrm{GeV}$, $\chi^{2}/\mathrm{ndf}$ is 1.5 with Eq.~\eqref{eq:x_ours} and 1.9 with the threshold value, with 70 degrees of freedom. The data thus disfavour the threshold value. Below $3\,\mathrm{GeV}$, where 80 to 85\% of the measured cross section lies, they do not discriminate: $\chi^{2}/\mathrm{ndf}$ is 0.9 and 1.1, respectively, although the experimental uncertainties alone would favour the threshold value.

\subsection{Effect on the prompt neutrino flux\label{subsec:dipole_flux}}
The approximation of the momentum of the heavy quark affects the $x_{E}$ spectrum of the charmed hadrons, and thereby the flux. In our calculation, the heavy quark carries a fraction $z$ of the momentum of the pair, i.e.\ $x_{Q}=zx_{p}$. ERS and BEJKRSS give it the full momentum of the pair, $x_{Q}\simeq x_{p}$ (text below Eq.~(26) of Ref.~\cite{Enberg:2008te} and Sec.~2.4 of Ref.~\cite{Bhattacharya:2016jce}). For a primary cosmic-ray spectrum with slope $\gamma=3$, the contribution of a heavy quark to the flux is proportional to $x^{2}_{Q}$ (Sec.~\ref{subsec:pair}). A pair with momentum fraction $x_{p}$ then contributes in proportion to $x^{2}_{p}$ in their calculations, instead of $\langle z^{2}\rangle x^{2}_{p}$, with $\langle z^{2}\rangle\approx0.35$. This makes their flux larger by a factor $1/\langle z^{2}\rangle\approx2.9$ than it would be with $x_{Q}=zx_{p}$. 

The flux of ERS is larger than ours by a factor of 2.4 to 2.7 for neutrino energies $E_{\nu}>10^{4}\,\mathrm{GeV}$ and the same primary spectrum (Sec.~\ref{sec:flux}). To determine the effect of the approximation $x_{Q}\simeq x_{p}$ on this ratio, we calculate the $x_{E}$ spectrum of $D^{0}$ mesons in $p$-air collisions with the dipole formulas and the inputs of ERS, including their FFs, once with $x_{Q}\simeq x_{p}$ and once with $x_{Q}=zx_{p}$. We then integrate the spectra with the weight $x^{2}_{E}$, since the flux of $D^{0}$ mesons is approximately proportional to this integral for $\gamma=3$. With $x_{Q}\simeq x_{p}$, the integral is 2.3 to 2.5 times ours for projectile energies $10^{5}<E_{p}<10^{9}\,\mathrm{GeV}$, where our result includes the factor $K_{D^{0}}$. This is close to the ratio of the fluxes. With $x_{Q}=zx_{p}$, it is only 0.8 to 0.9 times ours. Without the approximation of $x_{Q}$, the flux of ERS would thus be close to ours.

BEJKRSS use three different dipole cross sections, one of which is that of Ref.~\cite{Soyez:2007kg}, as in the calculation of ERS. With this one and their other inputs,\footnote{BEJKRSS use the gluon PDF of CT14 at leading order, which we replace by the one of CTEQ6L1~\cite{Pumplin:2002vw}. With that of Ref.~\cite{Martin:2002dr}, the integral for $x_{Q}\simeq x_{p}$ is about 20\% larger.} the integral is about 1.3 times ours with $x_{Q}\simeq x_{p}$, and about half of ours with $x_{Q}=zx_{p}$. The published dipole flux of BEJKRSS agrees with ours within the uncertainties (Sec.~\ref{sec:flux}). Without the approximation of $x_{Q}$, it would thus be about half as large as ours.

A normalisation factor between 2 and 5 is common in leading-order calculations of charm production that are compared with LHC data. It is 4.8 in the recent CGC calculation of Ref.~\cite{Salazar:2026bmt} at $\sqrt{s}=5.02\,\mathrm{TeV}$ and $p_{T}>2\,\mathrm{GeV}$, which is based on the same partonic cross section as ours, 2.5 in the CGC calculation of Ref.~\cite{Ma:2018bax}, 2.3 in $k_{T}$ factorisation~\cite{Bhattacharya:2023zei}, and 3 in the collinear calculation of \textsc{Qgsjet}-III~\cite{Ostapchenko:2025jlz}. The CGC calculation of Ref.~\cite{Ducloue:2016ywt}, which uses the same dipole amplitude and the same treatment of the nucleus as ours, only gives the nuclear modification factor, in which the normalisation cancels.

On the other hand, some calculations in the dipole picture describe the LHCb spectra without such a factor, except at small $p_{T}$~\cite{Goncalves:2017chx,SampaiodosSantos:2021tfh,Lima:2024ksd}. One of them~\cite{Lima:2024ksd} uses the same fixed coupling as ERS and BEJKRSS, $\alpha_{s}=0.373$, which increases the cross section by a factor of 1.5 compared with $\alpha_{s}(4m^{2}_{Q})=0.24$.

\section{Comparison with a collinear NLO calculation at central and forward rapidities\label{sec:frag_short}}

In this section, we test the normalisation and the FF, which are both important for the flux, with a collinear calculation of $pp\to c\bar{c}X$ at next-to-leading order (NLO). We compare it with the prompt $D^{0}$ cross sections measured at $\sqrt{s}=13\,\mathrm{TeV}$ by ALICE at $|y|<0.5$~\cite{ALICE:2023sgl} and by LHCb at $2<y<4.5$~\cite{LHCb:2015swx}, and, at forward rapidity, also with the CGC calculation. The latter does not apply at central rapidity, where the projectile is not dilute. 

\subsection{Set-up of the NLO calculation \label{subsec:nlo_setup}}
The NLO calculation is done with \textsc{MadGraph5\_aMC@NLO}~\cite{Alwall:2014hca} at fixed order, without parton shower, and with three active flavours. The PDF set (CT18NLO\_NF3~\cite{Hou:2019efy}), the charm mass, and the FF (Table~\ref{tab:ff}, with $f_{D^{0}}=0.584$) are those of the CGC calculation.\footnote{For LHCb, $\xi$ is the fraction of the light-cone momentum of the quark, as in Eq.~\eqref{eq:sigma_D}. At $y\approx0$, this definition would shift the mesons of both hemispheres towards $y=0$, because they are heavier than the quark. For ALICE, we therefore apply $\xi$ to $p_{T}$ at fixed rapidity.} The central scale is $\mu_{R}=\mu_{F}=H_{T}/2$, and we vary it with the seven-point prescription. The LHCb cross sections are for $D^{0}+\bar{D}^{0}$, and those of ALICE for $D^{0}$ alone, which we compare with half of the calculated sum.

\subsection{Normalisation \label{subsec:nlo_norm}}
We multiply the NLO calculation by one constant factor for each experiment, which we determine in two ways (Table~\ref{tab:frag_factors}). The first is the ratio of the measured to the calculated cross section, integrated over $p_{T}<8\,\mathrm{GeV}$. It is the relevant one for the flux, to which all values of $p_{T}$ contribute. The second is a fit for $p_{T}>1.5\,\mathrm{GeV}$, with the experimental covariance matrix for LHCb, and with uncorrelated uncertainties for ALICE, which gives no correlations between its data points. The integrated cross section requires a factor of 1.7 for LHCb and 1.6 for ALICE. The data thus lie above the NLO calculation at the central scale, by a similar factor at central and forward rapidities, but within its scale uncertainty, close to the upper edge. This factor hardly depends on the FF, which only redistributes the mesons in $p_{T}$ and $y$. The fitted factor is larger, 2.8 and 2.2, because fragmentation softens the spectrum: for $\xi=1$, it is only 1.2 and 1.1. The factors increase with the charm mass: for $m_{Q}=1.3\,\mathrm{GeV}$, the integrated cross section only requires a factor of 1.3. With ABMP16~\cite{Alekhin:2018pai}, the factors are 6 to 11\% smaller than with CT18NLO\_NF3.

\begin{table}[t]
\centering
\small
\begin{tabular}{lccccc}
\hline
& & \multicolumn{2}{c}{LHCb, $2<y<4.5$} & \multicolumn{2}{c}{ALICE, $|y|<0.5$}\\
PDF set & $m_{Q}$ [GeV] & $p_{T}<8\,\mathrm{GeV}$ & fit & $p_{T}<8\,\mathrm{GeV}$ & fit\\
\hline
CT18NLO\_NF3 & 1.5 & 1.7 (1.0--4.5) & 2.8 (1.7--4.1) & 1.6 (0.9--4.8) & 2.2 (1.3--3.5)\\
CT18NLO\_NF3, $\xi=1$ & 1.5 & 1.6 (0.9--4.5) & 1.2 (0.8--2.4) & 1.6 (0.9--5.1) & 1.1 (0.7--1.7)\\
ABMP16\_3\_nlo & 1.5 & 1.5 (0.9--4.0) & 2.6 (1.6--3.9) & 1.4 (0.8--4.1) & 2.0 (1.2--3.2)\\
CT18NLO\_NF3 & 1.3 & 1.3 (0.7--3.9) & 2.5 (1.5--3.8) & 1.3 (0.7--4.3) & 1.9 (1.1--3.3)\\
CT18NLO\_NF3 & 1.7 & 2.1 (1.3--5.1) & 3.3 (2.1--4.9) & 2.0 (1.1--5.5) & 2.5 (1.5--3.8)\\
\hline
\end{tabular}
\caption{Factors by which the collinear NLO calculation has to be multiplied to describe the $D^{0}$ data at $\sqrt{s}=13\,\mathrm{TeV}$: for the cross section integrated over $p_{T}<8\,\mathrm{GeV}$, and from a fit for $p_{T}>1.5\,\mathrm{GeV}$. In brackets: range for the seven choices of scales. The upper ends of the ranges for $p_{T}<8\,\mathrm{GeV}$ come from $\mu_{F}=H_{T}/4$, which at low $p_{T}$ can lie below the lowest scale of the PDF sets.\label{tab:frag_factors}}
\end{table}

\subsection{Shape of the \texorpdfstring{$p_{T}$}{pT} spectra \label{subsec:nlo_shape}}
\begin{figure}[tp]
\centering
\includegraphics[scale=0.93]{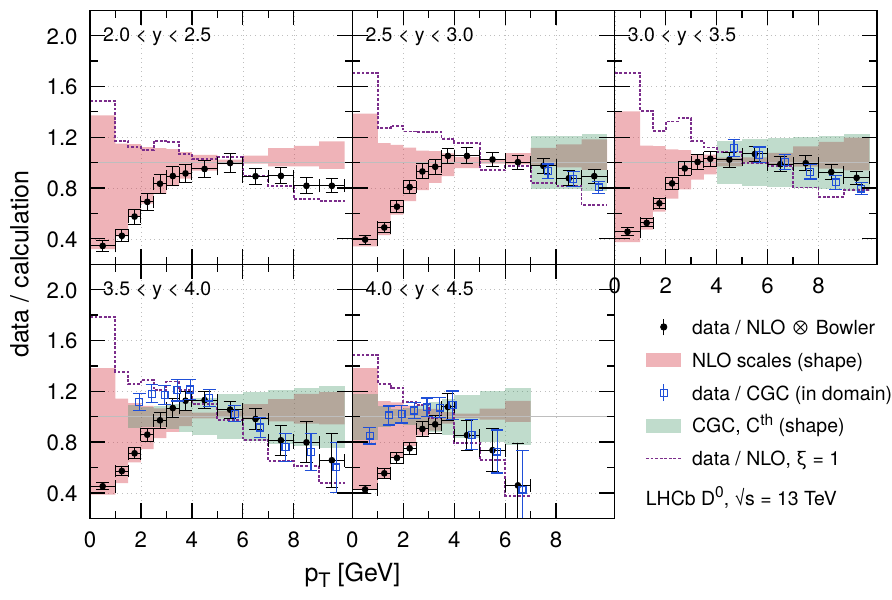}\\[2mm]
\includegraphics[scale=0.93]{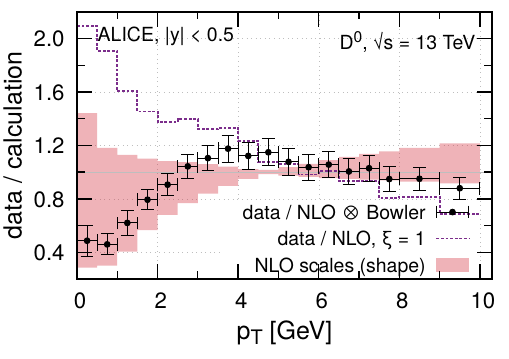}
\caption{Prompt $D^{0}$ cross sections measured at $\sqrt{s}=13\,\mathrm{TeV}$ by LHCb~\cite{LHCb:2015swx} in five ranges of rapidity (top), and by ALICE~\cite{ALICE:2023sgl} at central rapidity (bottom), divided by the collinear NLO calculation (black), and by the CGC calculation with $K_{D^{0}}=2.66$ (blue). The latter is shown only within its domain (Sec.~\ref{subsec:data}), which contains no data point at $2<y<2.5$. The NLO calculation is multiplied by the fitted factors of Table~\ref{tab:frag_factors}, 2.8 for LHCb and 2.2 for ALICE. Error bars: total experimental uncertainties, without those of the luminosity and the branching fraction for ALICE. Dashed line: the same for $\xi=1$, with the factors 1.2 and 1.1. Red band: seven-point scale variation of the NLO calculation, with the factor of each experiment refitted for each choice of scales. The band is narrow where the refitted predictions cross. Green band: square root of the diagonal elements of $C^{\mathrm{th}}$ (Sec.~\ref{subsec:chi2}).\label{fig:frag_lhcb}}
\end{figure}

Fig.~\ref{fig:frag_lhcb} shows the data divided by the calculations, with the fitted factors. The ratio to the NLO calculation has a similar shape at central and forward rapidities. It rises up to $p_{T}\approx4\,\mathrm{GeV}$, and falls again at larger $p_{T}$. For $p_{T}>1.5\,\mathrm{GeV}$, its root-mean-square deviation from one is 18\% for LHCb and 10\% for ALICE. For $\xi=1$, it is 23\% and 25\%. The ALICE data thus favour the FF, although less clearly for $m_{Q}=1.3\,\mathrm{GeV}$, where the deviation is 13\% with the FF and 16\% for $\xi=1$. The LHCb data do not clearly distinguish between the two at NLO: for $m_{Q}=1.5\,\mathrm{GeV}$, the deviation is smaller with the FF, but $\chi^{2}/\mathrm{ndf}$ with the experimental uncertainties alone is smaller for $\xi=1$. Below $1\,\mathrm{GeV}$, the ratio is only 0.3 to 0.5, still within the scale uncertainty, whereas for $\xi=1$ it is 1.5 to 2.1. At low $p_{T}$, the shape of the data thus lies between these two cases.

For $4<y<4.5$, where the domain of the CGC calculation extends to $p_{T}=0$, the ratio of the data to the CGC calculation is 0.85 below $1\,\mathrm{GeV}$, and stays between 1.01 and 1.09 for $1<p_{T}<4\,\mathrm{GeV}$. At larger $p_{T}$, the ratios to both calculations fall below one in most rapidity ranges: both calculated spectra are harder than the data. For the CGC calculation, the deviation of each data point above $5\,\mathrm{GeV}$ is at most 1.5 standard deviations of the combined experimental and theoretical uncertainty.

\subsection{Relevance for the prompt neutrino flux \label{subsec:nlo_flux}}
\begin{figure}[tp]
\centering
\includegraphics{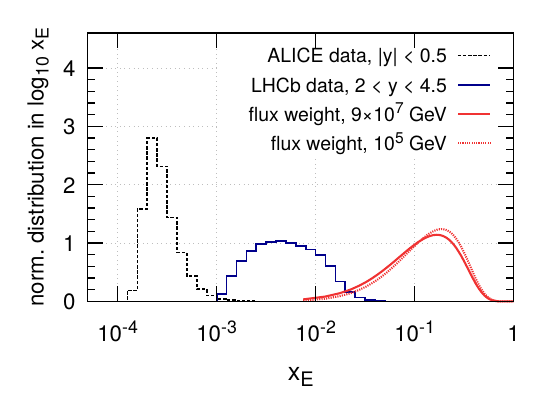}
\caption{Distribution in $x_{E}$ of the prompt $D^{0}$ cross sections measured by ALICE~\cite{ALICE:2023sgl} and LHCb~\cite{LHCb:2015swx} at $\sqrt{s}=13\,\mathrm{TeV}$, with $x_{E}=m_{HT}e^{|y_{H}|}/\sqrt{s}$, and of the $D^{0}$ spectrum in $p$-air collisions (Sec.~\ref{subsec:pair}) weighted with $x_{E}^{2}$, at projectile energies of $9\times10^{7}$ and $10^{5}\,\mathrm{GeV}$, each normalised to unit area in $\log_{10}x_{E}$.\label{fig:frag_xE_short}}
\end{figure}

Fig.~\ref{fig:frag_xE_short} shows how far these tests apply to the flux. The median of $x_{E}$ is $2.5\times10^{-4}$ for the ALICE data and $4.8\times10^{-3}$ for the LHCb data at $13\,\mathrm{TeV}$, which do not extend beyond 0.05. The $D^{0}$ spectrum in $p$-air collisions, weighted with $x_{E}^{2}$, has its median at $x_{E}=0.12$ to 0.14, and 82 to 87\% of it lies at $x_{E}>0.05$. In this region, both the normalisation and the FF are extrapolated, and the prompt flux remains sensitive to the hadronisation (Sec.~\ref{subsec:ffxE}), which only data at large $x_{E}$ can constrain.

\section{Prompt neutrino flux\label{sec:flux}}

Diffuse prompt atmospheric neutrino fluxes can be obtained by solving a system of coupled differential equations for the evolution of different particle species in the atmosphere, accounting for their production by primary CR and secondary interactions with the Air nuclei, decay and regeneration~\cite{Gaisser:2016uoy}. Approximate solutions to these equations can be obtained by the method of $Z$-moments~\cite{Lipari:1993hd}. We adopt it in this work, following the standard methodology used and discussed in a number of earlier papers.

The core of the computation is the generation of the $x_E$ differential distribution for the production of the $D^\pm$, $D^0$, $\bar{D}^0$, $D_s^\pm$, $\Lambda_c^\pm$ in nucleon-Air collisions, for which we use the CGC approach discussed in previous sections. In fact, we approximate Cosmic Ray (CR) ion primaries as a superposition of nucleons, as customarily done in earlier works. In the computation of the $Z$-moments for the production of these hadrons, the $x_E$ distributions are weighted by ratios of CR all-nucleon fluxes. We employ CR all-nucleon spectra derived from CR all-particle spectra under different assumptions for the composition of the latter. On the other hand, the CGC formalism allows us to describe the air nuclei by the optical Glauber approach, as described in Eq.~\eqref{eq:Glauber} and below.

For other inputs entering the computation of these $Z$-moments, as well as for the computation of the $Z$-moments for hadron decays, giving rise to neutrinos, we follow Ref.~\cite{Zenaiev:2019ktw}, that, in turn, is inspired by previous works. This allows consistent comparisons with predictions of a number of earlier papers adopting the $Z$-moment approach.

\begin{figure}
\centering
\includegraphics[width=1\linewidth]{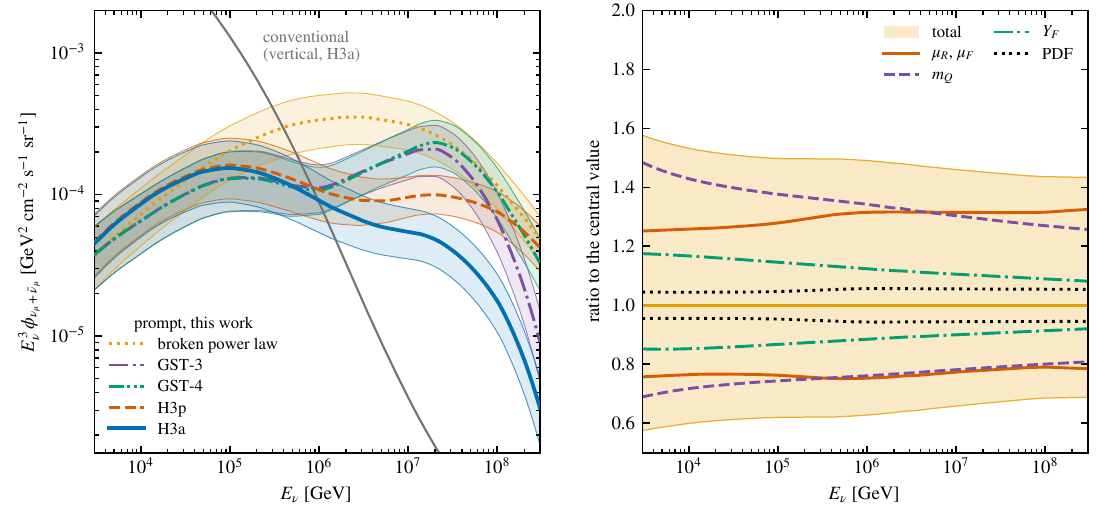}
\caption{Left: prompt ($\nu_{\mu}+\bar{\nu}_{\mu}$) flux in vertical direction, according to our CGC approach, as a function of the neutrino energy in the laboratory frame, for the BPL, GST-3 and GST-4~\cite{Gaisser:2013bla}, H3p and H3a~\cite{Gaisser:2011klf} primary CR all-nucleon spectra. Each prediction is accompanied by its global CGC uncertainty band. The grey line is the conventional flux for the H3a spectrum in the vertical direction, calculated with \textsc{MCEq}~\cite{Fedynitch:2015zma} using the \textsc{Sibyll}-2.3d~\cite{Riehn:2019jet} hadronic interaction model. Right: ratio of the global CGC uncertainty band to the central prediction, for the BPL spectrum. The lines delimit the contributions due to 7-point hard scale ($\mu_{R}$, $\mu_{F}$), rapidity factorisation scale $Y_{F}$, charm pole mass, and PDF variation. The global CGC uncertainty band also contains the smaller contributions of $C^{2}$ variation, FF and $K_{H}$ fit uncertainties. The uncertainty related to the non-universality of the hadronisation mechanism at large $x_{E}$ is not included (Sec.~\ref{subsec:ffxE}).
}
\label{fig:fluxunc}
\end{figure}

Our predictions for prompt ($\nu_\mu$ + $\bar{\nu}_\mu$) fluxes, together with a number of uncertainties, are shown in Fig.~\ref{fig:fluxunc}. In the left panel, we compare predictions using as input five different all-nucleon CR spectra, obtained under different assumptions for CR composition: the broken power law (BPL), the GST-3, GST-4, H3p and H3a fluxes. They differ, and, as a consequence, the predictions for prompt neutrino fluxes differ at high energies. This is a direct consequence of the fact that, above the so-called ``knee'' of primary CR energy spectra, the composition is not measured directly, but is determined indirectly from comparison of experimental data from Extended Air Showers (EAS) to theoretical predictions, a procedure accompanied by a number of uncertainties, reflecting the difficulty of describing different EAS observables simultaneously with the same hadronic interaction model. The CR composition is thus still a topic of active and intense debate in the high-energy astroparticle physics community. More details on the CR spectra considered in this work can be found in the original references. Although some more recent determinations of the composition exist (see e.g.~\cite{Dembinski:2017zsh}), on the basis of the most recent high-energy CR experimental data and refined procedures, the results still lie in the ballpark of these earlier works and the BPL hypothesis. As expected, a lighter composition for the extragalactic CR component (as occurring, e.g., in the H3p flux) gives rise to larger prompt neutrino fluxes at high energy with respect to heavier ones (e.g.\ H3a), as can be seen by comparing the prompt neutrino flux predictions depicted in different colours in the left panel of Fig.~\ref{fig:fluxunc}. Uncertainties emerging from the composition can be compared to those emerging from the combination of a number of sources affecting the CGC calculations. The global CGC uncertainty is represented by a band accompanying each central prediction in the left panel of Fig.~\ref{fig:fluxunc}, whereas the ratio of the CGC uncertainty band with respect to the central prediction is shown in the right panel of Fig.~\ref{fig:fluxunc} in the case of the BPL CR primary all-nucleon spectrum. The global CGC uncertainty is slightly asymmetric and amounts to approximately $+46\%$ and $-34\%$ at $E_\nu \sim 10^7$~GeV.

In the latter panel, one can also appreciate the contribution to the global band (depicted as a filled band) of different kinds of uncertainties (limited by different lines). In our CGC computation the largest uncertainties are provided by the charm quark pole mass variation and by the uncertainties related to missing higher orders. The latter originate from two variations: the 7-point variation of $\mu_R$ and $\mu_F$ and the variation of the rapidity factorisation scale $Y_F$, typical of CGC computations. We observe that, since our CGC computation is LO and we rescale LO predictions by a $K$-factor fitted to LHCb data to account for normalisation effects due to missing higher orders, to avoid double counting, our hard-scale variations only account for residual shape effects, i.e.\ for each ($\mu_R$, $\mu_F$) combination we fit and use a different $K$-factor value. For this reason, our hard-scale uncertainty turns out to be smaller than the one affecting NLO QCD computations in collinear factorisation where no $K$-factors are typically incorporated and absolute predictions are instead presented. One can also observe that the shape of the ($\mu_R$, $\mu_F$) uncertainty band is not varying monotonically and slightly decreases around $E_\nu \sim 5\times 10^6$~GeV. Neutrinos at these energies are produced by interactions at the LHC energies at which the $K$-factors for the CGC calculation were fitted. 

On the other hand, charm mass and PDF uncertainties are not affected by $K$-factor effects and affect both the shape and the normalisation of our central result. When using the CT18NLO PDF set, PDF uncertainties turn out to be smaller than the other considered uncertainties, even at the highest neutrino energies considered in this work, i.e.\ $E_{\nu} = 3\times 10^8$~GeV in the laboratory frame, where they amount to $\sim \pm 5$\% (see uncertainty delimited by dotted lines in the right panel of Fig.~\ref{fig:fluxunc}). We recall that the CT18NLO PDF uncertainty considered here only affects the projectile nucleon, whereas the target nucleus (Air) is described by the CGC, and not by PDFs, in the hybrid CGC approach used in this work. This makes the calculation particularly interesting at high energy, where the use of hybrid CGC, instead of the collinear factorisation formalism, eliminates the issue related to our limited knowledge of low-$x$ gluon PDFs, which would cause PDF uncertainties to blow up, as clearly shown in some earlier work in collinear factorisation (see, e.g.,~\cite{Benzke:2017yjn}).

The uncertainties on $C^2$ and those emerging from the fit of FFs to Belle data and from the $K$-factor fit to LHCb data also contribute to the global CGC band, but they are not depicted explicitly, because they are smaller than those shown. 

On the other hand, the global uncertainty band does not include the uncertainty from the non-universality of the hadronisation mechanism at large $x_{E}$ (see Sec.~\ref{subsec:prosa}). The Belle data determine the FFs in $e^{+}e^{-}$ annihilation, but in hadron-hadron collisions a charm quark produced in the forward direction can also interact with the beam remnants. The LHCb data are compatible with the FFs from Belle, but only test the FFs in the region $x_{E}\lesssim0.1$, while contributions to the prompt neutrino flux come also from larger $x_E$ values. In this latter region parton shower~+~hadronisation mechanisms as implemented in Monte Carlo generators like e.g.\ \textsc{Pythia}~8~\cite{Sjostrand:2014zea}, also including beam remnant effects, produce harder $x_E$ spectra than those arising in our FF description. These differences are not included in our uncertainty bands on prompt neutrino fluxes.

In the left panel of Fig.~\ref{fig:fluxunc} it is possible to compare the prediction for prompt neutrino fluxes using the H3a primary CR all-nucleon energy spectrum (blue band) with the conventional neutrino flux calculated with the \textsc{MCEq}~\cite{Fedynitch:2015zma} solver of cascade equations using as input the \textsc{Sibyll}-2.3d~\cite{Riehn:2019jet} hadronic interaction model (grey line). One can see that the prompt flux exceeds the conventional one at energies of the order of a PeV, with an uncertainty in the interval between 0.6 and 1.5 PeV. At these energies the number of events collected so far at Very Large Volume Neutrino Telescopes is limited. Upgrades of IceCube to IceCube-Gen2, greatly increasing the detector volume, and reaching full size in the development of the KM3NeT detector, will be crucial to increase the statistics around and above $E_\nu = 1$~PeV. As a consequence of the dominance of conventional atmospheric neutrinos at low energies and of the presence of neutrinos from far astrophysical sources at very high energy, the prompt atmospheric neutrino flux has not been observed yet by any Neutrino Telescope collaboration. Upper limits have been obtained by the IceCube collaboration in an analysis of upgoing muon tracks from the Northern hemisphere~\cite{IceCube:2016umi} and, more recently, in the analysis of Ref.~\cite{Abbasi:2025rmj}. These upper limits have been established at relatively low energy ($E_\nu \sim 10^4$--$10^5$~GeV) and extrapolated to higher ones. They have been obtained using assumptions for the shape of the prompt neutrino flux. In particular, in the 2016 analysis, the ERS prompt neutrino flux was used, whereas in the most recent analysis, predictions obtained with \textsc{MCEq} using as input \textsc{Sibyll}-2.3c were employed.

\begin{figure}
\centering
\includegraphics[width=1\linewidth]{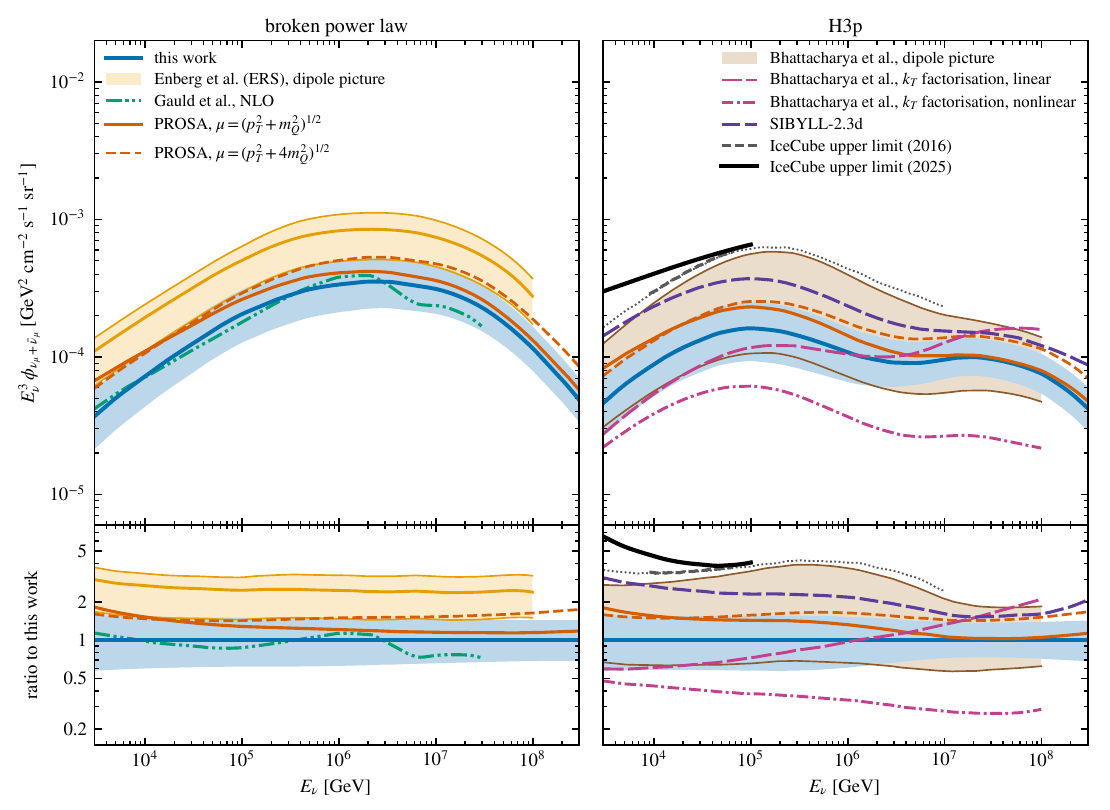}
\caption{Central predictions for
prompt ($\nu_\mu$+$\bar{\nu}_\mu$) flux
according to our CGC approach with CGC uncertainty band (blue line and band) compared to predictions from earlier works in different approaches: collinear factorisation (GRRST and PROSA 2019 with two different hard scales), dipole formalism (ERS and BEJKRSS), $k_T$ factorisation with linear and with non-linear evolution
(BEJKRSS), and the \textsc{Sibyll}-2.3d hadronic interaction model. In the right panel the IceCube upper limits on prompt neutrino fluxes~\cite{IceCube:2016umi, Abbasi:2025rmj} are also shown.
The left panel uses as input the BPL CR all-nucleon spectrum, whereas the right panel uses H3p. See text for more details.
}
\label{fig:fluxcompa}
\end{figure}

A comparison of our predictions to the IceCube upper limits, as well as to predictions by a number of different authors, using different methodologies, is shown in Fig.~\ref{fig:fluxcompa}. The BPL and the H3p all-nucleon primary CR spectra have been used respectively in the left and in the right panel, to be consistent with the predictions from earlier works used in the comparison. First of all, it is evident that the CGC predictions, also considering their uncertainty band, lie well below both the newest and the early IceCube upper limits mentioned above, lying about a factor of four and more than a factor of three below, respectively. 

Second, our CGC predictions turn out to be in good agreement with those in collinear factorisation using as input the same renormalisation and factorisation scale. In particular, they agree very well both with the GRRST predictions~\cite{Gauld:2015kvh} (left panel) and with those obtained with the PROSA 2019 PDFs~\cite{Zenaiev:2019ktw} with a scale $\mu_R = \mu_F = H_T/2$. Comparing with the latter, we find an excellent agreement at high energy (differences between central predictions of the order of 15\% or less for $E_\nu = 10$--$100$~PeV), whereas for decreasing energy, the CGC goes progressively out of steam due to its applicability only in a limited region of phase-space. In particular, it misses phase-space for small $x_E$ in the case of low $\sqrt{s}$, and, due to this fact, its predictions progressively depart from the PROSA 2019 ones at low $E_\nu$. The results indicate that our CGC approach, although producing smooth predictions even at lower energies, can be reliably used for prompt neutrino spectra for $E_\nu$ above approximately $10^4$ GeV. At this energy PROSA predictions are about 50\% larger than ours. We extend the plots to lower energies, i.e.\ $E_\nu = 3\times 10^3$~GeV, for illustrative purposes.

On the other hand, our CGC central predictions lie always below the central ones obtained with the PROSA 2019 PDFs and a hard scale $\mu_R = \mu_F = \sqrt{p_T^2 + 4 m_c^2}$, as chosen in Ref.~\cite{Zenaiev:2019ktw}, but are well in agreement also with the latter when considering their uncertainties (not shown in this plot).

The comparison with predictions in the dipole formalism by Refs.~\cite{Enberg:2008te} and~\cite{Bhattacharya:2016jce} is reported in the left and right panels of the same Fig.~\ref{fig:fluxcompa}, respectively. Our predictions lie systematically below the ERS ones, with only a marginal overlap of the uncertainty bands. The shape in the region of validity of our CGC calculation ($E_\nu > 10^4$~GeV) is the same, but the ERS predictions turn out to be a factor of 2.4 to 2.7 larger than ours, as shown in the lower inset of the left panel, where ratios to our prediction are reported. The main reason why ERS predictions are higher than ours is that they identify the momentum fraction of the charm quark with that of the $c\bar{c}$ pair, which increases their flux, nearly independently of $E_\nu$.  
The other approximations and inputs of their approach increase the charm cross section, with an effect similar to that of our $K$-factor (Sec.~\ref{subsec:dipole_norm}).

On the other hand, our predictions and most of their uncertainty band are within the uncertainty band of the BEJKRSS dipole predictions reported in Ref.~\cite{Bhattacharya:2016jce} (see right panel of Fig.~\ref{fig:fluxcompa}), which have a much larger uncertainty band than the older ERS, due to the fact that this band is the envelope of predictions with three different dipole cross sections. As discussed in Sec.~\ref{sec:earlier}, the dipole approaches are characterised by a number of approximations not included in our description, which is more general.

Furthermore, our predictions turn out to be between a factor of two and four larger than the central predictions in the $k_T$-factorisation approach with non-linear effects included in the evolution also adopted by BEJKRSS: this is partly due to the fact that nuclear effects reduce their flux by up to 50\%, compared with a few percent in our calculation (we fit $K$ to LHCb data).

On the other hand, our predictions turn out to agree for $E_\nu \sim 1$~PeV with the BEJKRSS ones in $k_T$ factorisation with linear evolution. In the paper, BEJKRSS claim that their $k_T$ approach is not applicable at low energies. However, the shape of the predictions at high energies, increasing with $E_\nu$, such that they become twice as large as ours for $E_\nu \sim$ 100~PeV, is totally different from the shape of our central predictions, decreasing with $E_\nu$ at high energies, and also from the shape of predictions in other approaches.

\section{Conclusions\label{sec:conclusions}}
Prompt atmospheric neutrino fluxes, generated by the collision of CR primaries with the Air nuclei, are a background to the flux of astrophysical neutrinos from distant astrophysical sources, relevant at high energies. In this work we compute them by means of a hybrid dilute-dense CGC formalism. The use of the hybrid formalism stems from the fact that the projectile CR nucleon is typically probed at moderate $x$, where we describe it in terms of TMD-PDFs when evaluating $p_T$ distributions and of PDFs when evaluating other distributions, whereas the target Air nucleus is typically probed at small $x$. We model the latter in terms of a CGC. We provide a detailed description of the formalism and of its difference with respect to the collinear factorisation one. We also explain in detail how the so-called dipole approaches, adopted in some computations of prompt neutrino fluxes widely used by the Neutrino Telescope community, can be obtained from our more general approach, by a number of approximations. We point out that these approximations are not always justified, at least from the theory point of view.

On the other hand, the main limitation of our formalism is the fact of being leading order. A very extensive work, beyond the scope of this paper, is needed to add higher-order corrections in a rigorous way. In this work, we compensate for this present limitation in a practical effective way by rescaling our predictions by $K$-factors obtained by fit to LHCb experimental data on inclusive charmed hadron production in $pp$ and $p\mathrm{Pb}$ collisions.
We estimate cross sections for charmed-hadron
production by convolving our predictions with Fragmentation Functions that we fit to Belle data, assuming universality of fragmentation.
The fit of the $K_{H}$-factors leads to $\chi^{2}/\mathrm{ndf}=1.36$ when the uncertainties of the calculation are included, but it is clear that the phase-space region probed at Neutrino Telescopes is wider than the ones tested by Belle and LHCb charm-hadron production. For a primary spectrum with slope $\gamma=3$, 60 to 70\% of the flux of $D^{0}$ mesons comes from $x_{E}>0.09$, beyond the range of the LHCb data.

We also show that the robustness of our approach is limited to high enough energies and to forward rapidities. At LHC energies, the calculation is reliable above a minimal $p_{T}$ that decreases with increasing rapidity, and for $y>4$ in the full range of $p_{T}$ that we fit.
In practice, our predictions for prompt neutrino fluxes can be considered reliable for neutrino energies in the lab frame $E_\nu > 10^4$~GeV. This is not a practical issue/relevant limitation for studies at Neutrino Telescopes, since at energies of the order of $10^4$ GeV the prompt neutrino flux is about two orders of magnitude below the conventional one and even more at lower energies.

On the other hand, our predictions are indeed reliable at high energies, and are characterised by uncertainty bands smaller than various other computations using different frameworks. 
This is of particular relevance in the region where the prompt flux becomes larger than the conventional one, that we estimate to be around $E_\nu \sim 0.6 - 1.5$ PeV in the vertical direction and for the H3a spectrum. In this region and above it our predictions agree well with those computed at NLO in collinear factorisation (without $K$-factors), that are however characterised by a larger uncertainty band. 
They also agree within the uncertainties with a dipole calculation in Ref.~\cite{Bhattacharya:2016jce}, while they are a factor 2.4 to 2.7 lower 
than the earlier and quite well-known ERS estimate~\cite{Enberg:2008te} in dipole picture. 

This is mainly because ERS identify the energy of the charm quark with that of the quark-antiquark pair. Our predictions lie about a factor of four or more below the latest upper limit of IceCube~\cite{Abbasi:2025rmj}.

Besides setting up a basis on top of which developing a robust theory program for going higher-order, this work might be extended in many directions of interest for astroparticle physics, where it is worth exploring the extent of validity of the CGC-hybrid approach.
This is indeed a tool-kit for further explorations in the field, especially at very large CR energies, not reachable at terrestrial colliders. 

\acknowledgments

We thank Jean-Philippe Lansberg for stimulating discussions. The work of PT\ is supported by Fondazione di Sardegna through the project ``Studies of charmonia and bottomonia to understand quarkonium formation and transverse momentum dependent distributions in both collider and fixed-target modes at the Large Hadron Collider at CERN'', No.\ F83C26000350007. 
The work of AJRR is supported financially by Taighde \'Eireann -- Research Ireland under Grant number GOIPG/2023/5087.

\paragraph{AI statement:} PT and AJRR have made use of Claude (Anthropic) to write and test some of the numerical codes used in this work, and to draft and edit some parts of the manuscript. PT and AJRR are fully responsible for the predictions, the results and the text.

\appendix

\bibliographystyle{JHEP}
\bibliography{atmnu_cgc}

\end{document}